\documentclass[twocolumn]{svjour3}  
\usepackage[T1]{fontenc}
\usepackage{dsfont}               
\usepackage{mathrsfs,longtable}             
\usepackage{units}
\usepackage{slashed}              
\usepackage{amsmath}
\usepackage{amssymb}
\usepackage{amsbsy}
\usepackage{amsfonts}
\usepackage{epsfig,graphics}
\usepackage{graphicx}
\usepackage{dcolumn,multirow}
\usepackage{bm}
\usepackage{xcolor}
\usepackage{hyperref}
\hypersetup{
colorlinks=true,
linkcolor=blue,
breaklinks=true,
urlcolor=blue,
citecolor=blue}
\usepackage{amsmath}
\usepackage{xcolor}
\usepackage{ulem} 
\usepackage{comment}
\usepackage{lineno}
\usepackage{orcidlink}
\usepackage[percent]{overpic}
\RequirePackage[colorinlistoftodos,prependcaption,textsize=scriptsize,backgroundcolor=orange!20]{todonotes}

\newcommand{\bc}           {\begin{center}}
\newcommand{\ec}           {\end{center}}
\newcommand{\bq}           {\begin{eqnarray}}
\newcommand{\eq}           {\end{eqnarray}}
\newcommand{\be}           {\begin{eqnarray}}
\newcommand{\ee}           {\end{eqnarray}}
\newcommand{\bi}           {\begin{itemize}}
\newcommand{\ei}           {\end{itemize}}

\usepackage{booktabs}
\journalname{Eur. Phys. J. C}
\begin{document}
\title{\boldmath A gluonic component of the $\eta'$ from a global analysis of $\eta$--$\eta'$ mixing}
\titlerunning{A gluonic component of the $\eta'$}

\author{Eberhard Klempt$^{1}$\,\orcidlink{0000-0003-4179-9405} and Curtis A. Meyer$^{1,2}$\,\orcidlink{0000-0001-7599-3973}\\[3mm]
  {\small\normalfont
   $^{1}$\,Helmholtz-Institut f\"ur Strahlen- und Kernphysik der Rheinischen
   Friedrich-Wilhelms-Universit\"at, Nussallee 14--16, 53115 Bonn, Germany\\
   $^{2}$\,Department of Physics, Carnegie Mellon University, Pittsburgh,
   PA 15213, USA\\[1mm]
   e-mail: klempt@hiskp.uni-bonn.de}}

\authorrunning{E. Klempt and C.A. Meyer}

\maketitle
\begin{abstract}
We study $\eta$--$\eta'$ mixing in a global fit to radiative
transitions of light mesons, two-photon widths, spacelike transition
form factors, $B$-meson decays to $J/\psi P$, radiative $J/\psi$ and
$h_c$ decays, hadronic $J/\psi\to VP$ decays, and $\chi_{cJ}\to PP$.
The pseudoscalars are described as mixtures of the quark-flavor states
and an additional state $X_0$ in an SO(4) scheme. Production amplitudes
are built from connected quark lines, the disconnected flavor-singlet
combination, and direct couplings of $X_0$. The fit describes 85
measurements with $\chi^2=80.4$ for 58 degrees of freedom and yields
an admixture of $X_0$ in the $\eta'$ of
$Z_{\eta'}^2=0.121\pm0.015$, with a systematic range of
$0.106$--$0.132$. The admixture is established with $3.2\sigma$ by the
decays alone and with $4.0$--$6.5\sigma$ when the transition form
factors are included, depending on the treatment of the distribution
amplitudes. The quark-antiquark component that mixes with $X_0$ has
the flavor direction $\alpha=(30.4^{+4.9}_{-4.5})^\circ$, compatible
with the SU(3) singlet. The direct production of $X_0$ in
$J/\psi\to VP$, however, does not follow the pattern expected for a
flavor singlet. We tentatively interpret $X_0$ as a gluonic component
of the $\eta'$, most naturally associated with the axial anomaly.
\end{abstract}

\section{Introduction}
\label{sec:intro}

The $\eta$ and $\eta'$ mesons provide a particularly sensitive probe of
flavor symmetry and gluonic dynamics in quantum chromodynamics (QCD).
Their masses, especially the comparatively large mass of the $\eta'$,
reflect the role of the axial $U(1)$ anomaly
\cite{Witten:1978bc,tHooft:1976rip,Veneziano:1979ec}.
In the quark-flavor basis, the physical states are predominantly
mixtures of $|n\rangle=(|u\bar u\rangle+|d\bar d\rangle)/\sqrt{2}$
and $|s\rangle=|s\bar s\rangle$, conventionally described by a
mixing angle $\phi_P$ \cite{Feldmann:1998vh,Feldmann:1998sh}.
An open question is whether their wave functions also contain
an additional gluonic configuration. The identification of such an
admixture necessarily depends on the dynamical assumptions used to
interpret experimental observables.

The possibility of gluonic mixing has gained renewed attention
from glueball spectroscopy. Analyses of radiative $J/\psi$
decays have associated substantial gluonic strength with the
scalar-isoscalar sector \cite{Sarantsev:2021ein,Klempt:2021wpg}.
In the pseudoscalar sector, the $\eta(2370)$ with
$J^{PC}=0^{-+}$ is a candidate for a pseudoscalar glueball
\cite{BESIII:2023wfi,BESIII:2026mvn}, while the strong
production of the $\eta(1405)$ and $\eta(1475)$ in radiative
$J/\psi$ decays illustrates the complexity of gluon-rich
production of pseudoscalar mesons \cite{BESIII:2022chl}.
These observations motivate a quantitative search for gluonic
admixtures in the much lighter $\eta$ and $\eta'$ states,
without identifying a particular higher-mass resonance as
their mixing partner.

\begin{table*}[htbp]
\centering
\caption{Selected determinations of $\eta$--$\eta'$ mixing.
The angle $\phi_P$ refers to the quark-flavor basis (for this work,
$\phi_{23}$ of Sec.~\ref{sec:mixing});
$Z_{\eta'}^2$ denotes the gluonic fraction in the model
used by each analysis. Different model assumptions and
uncertainty definitions limit direct numerical comparisons.
A dash indicates that no value is listed here.}
\label{tab:mixing-literature}
\renewcommand{\arraystretch}{1.15}
\begin{tabular}{llcc}
\hline\hline
Analysis & Main processes & $\phi_P$ & $Z_{\eta'}^2$ \\
\hline
Bramon et al.~\cite{Bramon:1997mf}
 & $J/\psi\to VP$ & $37.8\pm1.7^\circ$ & -- \\
Escribano and Nadal~\cite{Escribano:2007cd}
 & $V\leftrightarrow P\gamma$ & $41.4\pm1.3^\circ$ & $0.04\pm0.09$ \\
Escribano~\cite{Escribano:2008rr}
 & $J/\psi\to VP$ & $44.5\pm4.3^\circ$ & $0.28\pm0.21$ \\
KLOE~\cite{Ambrosino:2009sc}
 & Radiative decays & $40.4\pm0.6^\circ$ & $0.12\pm0.04$ \\
BESIII~\cite{BESIII:2023fai}
 & $J/\psi\to\gamma\eta^{(\prime)}$ & $32.6^\circ$ or $35.4^\circ$ & -- \\
Belle~\cite{Belle:2012aa}
 & $B^0\to J/\psi\eta^{(\prime)}$ & $<42.2^\circ$ & -- \\
LHCb~\cite{LHCb:2025sgp}
 & $B^0_{(s)}\to J/\psi\eta^{(\prime)}$
 & $41.6^{+1.0}_{-1.2}{}^\circ$ & $0.222\pm0.055$ \\
This work
 & Global fit (Sec.~\ref{sec:global})
 & $38.0\pm0.4^\circ$ & $0.121\pm0.015$ \\
\hline\hline
\end{tabular}
\end{table*}

Electromagnetic and hadronic processes probe complementary
aspects of the meson wave functions. Radiative transitions
$V\rightarrow P\gamma$, two-photon decays, and the
spacelike transition form factors
$\gamma^*\gamma\to\eta^{(\prime)}$ constrain the
quark-flavor components. In the model considered here, an
additional gluonic component has no direct electromagnetic
coupling, but changes these amplitudes through the
normalization of the quark-antiquark components.
Charmonium decays can also involve direct gluon-mediated
production.

The use of $J/\psi$ decays to determine pseudoscalar
mixing has a long history. Seiden, Sadrozinski, and Haber
\cite{Seiden:1988rr} considered $J/\psi\to VP$ including
radiative decays, and Bramon, Escribano, and Scadron
\cite{Bramon:1997mf} included $\omega$--$\phi$ mixing.
Subsequent studies explored a possible gluonic component of
the $\eta'$ using radiative light-meson decays and
$J/\psi\to VP$ data \cite{Escribano:2007cd,Escribano:2008rr,Ambrosino:2009sc}.
More recently, radiative $J/\psi$ measurements and
$B^0_{(s)}\to J/\psi\eta^{(\prime)}$ decays have supplied
additional constraints
\cite{BESIII:2023fai,Belle:2012aa,LHCb:2025sgp}.
A recent analysis by Escribano and Royo
\cite{Escribano:2026qnj} has revisited the interpretation
of radiative decays in terms of flavor and gluonic mixing.
The diversity of conclusions, summarized in
Table~\ref{tab:mixing-literature}, illustrates the importance of
testing a common mixing description against several classes
of reactions rather than relying on any single process.

In this work we fit all these classes of reactions simultaneously,
with a common mixing matrix and process-dependent production
amplitudes. The data set comprises radiative transitions of light
mesons including $K^*\to K\gamma$, two-photon widths, the spacelike
transition form factors of $\eta$ and $\eta'$, the decays
$B^0_{(s)}\to J/\psi P$, the radiative decays $J/\psi\to\gamma P$
and $h_c\to\gamma P$, the hadronic decays $J/\psi\to VP$, and
$\chi_{c0,2}\to PP$. All decay data are taken from the Review of
Particle Physics in its online version (PDG Live, accessed 1 November
2026)~\cite{ParticleDataGroup:2026mpi}.  

Parts of this work were carried out with the assistance of the large language model Claude Opus 5.5 (Anthropic). Claude was used to write and run fitting codes, to cross-check analytic expressions against the numerical implementation, and to suggest wording and notation for parts of the manuscript. The inclusion of the spacelike transition form factors in the global fit was suggested by Claude. All results, derivations and text were checked by the authors, who take full responsibility for the content.

The paper is organized as follows. Section~\ref{sec:mixing} defines
the mixing scheme and Sec.~\ref{sec:amplitudes} the structure of the
production amplitudes. Section~\ref{sec:sectors} presents the data and
amplitudes sector by sector, together with their description in the
global fit. The global fit, its significance, and systematic
variations are discussed in Sec.~\ref{sec:global}, the interpretation
in Sec.~\ref{sec:discussion}. Section~\ref{sec:summary} summarizes the
results, and Appendix~\ref{app:data} lists the input data.

\section{Mixing scheme}
\label{sec:mixing}

We describe the flavor composition of the physical $\pi^0$, $\eta$,
and $\eta'$ mesons in a common framework that allows for isospin
violation and for mixing with an additional pseudoscalar configuration
$X_0$. The latter is introduced as an orthogonal basis state, without
assigning it a particular microscopic interpretation. Its presence in
the mixing matrix does not, by itself, establish a gluonic admixture;
this question is addressed in Sec.~\ref{sec:discussion}. Our
parametrization uses the four-state rotation convention of Escribano
and Royo~\cite{Escribano:2026qnj}, while all parameters are determined
independently from the data considered here.

\subsection{Quark-flavor basis and four-state mixing}
\label{subsec:mixing-scheme}

We define the neutral isovector and quark-flavor basis states by
\begin{equation}
 \pi_3=\frac{u\bar u-d\bar d}{\sqrt2},\qquad
 \eta_{\rm NS}=\frac{u\bar u+d\bar d}{\sqrt2},\qquad
 \eta_{\rm S}=s\bar s.
\end{equation}
Together with the fourth orthogonal state $X_0$, they are related to
the physical states by
\begin{equation}
 \begin{pmatrix}\pi^0\\\eta\\\eta'\\X\end{pmatrix}
 =R\begin{pmatrix}\pi_3\\\eta_{\rm NS}\\\eta_{\rm S}\\X_0\end{pmatrix},
 \qquad R\in SO(4),
 \label{eq:mix-R}
\end{equation}
with the rotation ordering
\begin{equation}
 R=\mathcal R_{23}\mathcal R_{12}^{T}\mathcal R_{13}^{T}
   \mathcal R_{14}^{T}\mathcal R_{24}^{T}\mathcal R_{34}^{T},
 \label{eq:mix-rotation}
\end{equation}
where $\mathcal R_{ij}$ acts in the $(i,j)$ plane with the nontrivial
block
\begin{equation}
 \begin{pmatrix}\cos\phi_{ij}&-\sin\phi_{ij}\\
                 \sin\phi_{ij}&\cos\phi_{ij}\end{pmatrix}.
\end{equation}
The rows of $R$ refer to the physical states and the columns to the
basis states,
\begin{align}
R=
\begin{pmatrix}
R_{\pi^0\pi_3} & R_{\pi^0{\rm NS}} & R_{\pi^0{\rm S}} & R_{\pi^0X_0}\\
R_{\eta\pi_3} & R_{\eta{\rm NS}} & R_{\eta{\rm S}} & R_{\eta X_0}\\
R_{\eta'\pi_3} & R_{\eta'{\rm NS}} & R_{\eta'{\rm S}} & R_{\eta' X_0}\\
R_{X\pi_3} & R_{X{\rm NS}} & R_{X{\rm S}} & R_{XX_0}
\end{pmatrix}.
\end{align}
Throughout this paper we denote the components of a physical
pseudoscalar $P$ by
\begin{align}
 \Pi_P&=R_{P\pi_3}, & X_P&=R_{P{\rm NS}},\nonumber\\
 Y_P&=R_{P{\rm S}}, & Z_P&=R_{PX_0},
 \label{eq:mix-components}
\end{align}
with $\Pi_P^2+X_P^2+Y_P^2+Z_P^2=1$. The quantity $Z_P^2$ is the
probability of the additional basis state in $P$; for the $\eta'$ it
is the central result of this work.
When $\phi_{12}=\phi_{13}=\phi_{14}=\phi_{24}=\phi_{34}=0$, the
familiar two-state relations are recovered,
\begin{align}
 \eta &=\cos\phi_{23}\,\eta_{\rm NS}-\sin\phi_{23}\,\eta_{\rm S},\\
 \eta'&=\sin\phi_{23}\,\eta_{\rm NS}+\cos\phi_{23}\,\eta_{\rm S}.
\end{align}
Thus $\phi_{23}$ coincides with the conventional quark-flavor mixing
angle $\phi_P$ only in this limit. With $\phi_{13}=\phi_{14}=0$, as
assumed below, and neglecting terms of order $\epsilon_{12}\equiv\sin\phi_{12}$, the
$\eta$ and $\eta'$ read
\begin{align}
 \eta&=c_{23}c_{24}\,\eta_{\rm NS}
 -\left(s_{23}c_{34}+c_{23}s_{24}s_{34}\right)\eta_{\rm S}\nonumber\\
 &\quad+\left(c_{23}s_{24}c_{34}-s_{23}s_{34}\right)X_0,\nonumber\\
 \eta'&=s_{23}c_{24}\,\eta_{\rm NS}
 +\left(c_{23}c_{34}-s_{23}s_{24}s_{34}\right)\eta_{\rm S}\nonumber\\
 &\quad+\left(c_{23}s_{34}+s_{23}s_{24}c_{34}\right)X_0,
 \label{eq:mix-etaetap}
\end{align}
with $s_{ij}=\sin\phi_{ij}$ and $c_{ij}=\cos\phi_{ij}$. The last terms
are $Z_\eta$ and $Z_{\eta'}$.

\paragraph{Isospin violation.}
Isospin violation can enter through $\phi_{12}$, $\phi_{13}$, and
$\phi_{14}$. In the radiative analysis of Ref.~\cite{Escribano:2026qnj}
all three angles are free. In the present analysis we retain only
$\epsilon_{12}$, which describes the mixing of $\pi_3$
with $\eta_{\rm NS}$ induced by the light-quark mass difference, and
set $\phi_{13}=\phi_{14}=0$. The angle $\phi_{13}$ is strongly
correlated with the $\omega$--$\phi$ mixing angle 
$\phi_V$ defined in Eq.~(\ref{vectormix}) 
and acts as a substitute for
it; with $\phi_{13}=0$ the radiative data alone determine
$\phi_V=(3.34\pm0.08)^\circ$, in agreement with the KLOE value
$(3.32\pm0.09)^\circ$~\cite{Ambrosino:2009sc}. A direct admixture of
$X_0$ in the $\pi^0$ through $\phi_{14}$ requires both isospin and
flavor-singlet breaking and is therefore of second order; it is, in
addition, constrained by the upper limit on $h_c\to\gamma\pi^0$.
The global fit gives $\epsilon_{12}=0.010\pm0.008$, compatible with
zero. 

\paragraph{The additional state.}
The fourth physical state, for $\phi_{14}=0$, reads
\begin{equation}
 X=-s_{24}\eta_{\rm NS}-c_{24}s_{34}\eta_{\rm S}
   +c_{24}c_{34}X_0 .
 \label{eq:mix-X}
\end{equation}
The flavor direction of its quark-antiquark component is
characterized by
\begin{equation}
 \tan\alpha=\frac{c_{24}s_{34}}{s_{24}} .
 \label{eq:mix-alpha}
\end{equation}
In this convention, $\alpha=0^\circ$ and $90^\circ$ describe
nonstrange and strange directions, respectively, and the
$SU(3)$-singlet direction corresponds to
$\alpha_{\rm singlet}=\arctan(1/\sqrt2)=35.26^\circ$.
The angle $\alpha$ determines the relative nonstrange and strange
amplitudes of the quark-antiquark part of $X$, but neither the size of
the admixture nor the microscopic nature of $X_0$.

\paragraph{Octet--singlet basis.}
The SU(3) basis states are
\begin{equation}
 |\eta_8\rangle=\frac{|u\bar u\rangle+|d\bar d\rangle
 -2|s\bar s\rangle}{\sqrt6},\qquad
 |\eta_1\rangle=\frac{|u\bar u\rangle+|d\bar d\rangle
 +|s\bar s\rangle}{\sqrt3}.
\end{equation}
The change of basis from $(\pi_3,\eta_8,\eta_1,X_0)$ to
$(\pi_3,\eta_{\rm NS},\eta_{\rm S},X_0)$ is the fixed orthogonal matrix
\begin{equation}
T=
\begin{pmatrix}
1&0&0&0\\
0&1/\sqrt3&\sqrt{2/3}&0\\
0&-\sqrt{2/3}&1/\sqrt3&0\\
0&0&0&1
\end{pmatrix},
\end{equation}
so that the mixing matrix in the octet--singlet basis is the product
$U=R\,T$.
This change of basis introduces no additional parameters.

\paragraph{Vector mesons.}
For the vector mesons we use
\begin{align}
 \omega&=c_V\,\omega_{\rm NS}-s_V\,\omega_{\rm S},\\
 \phi&=s_V\,\omega_{\rm NS}+c_V\,\omega_{\rm S},
 \label{vectormix}
\end{align}
with $c_V=\cos\phi_V$ and $s_V=\sin\phi_V$, and assume no admixture
of $X_0$ in the vector mesons. Isospin-violating $\rho$--$\omega$ mixing is not included; its
interference changes the partial widths by at most a few percent and
is already accounted for in their experimental extraction.

The free mixing parameters of the analysis are thus
$\epsilon_{12}$, $\phi_{23}$, $\phi_{24}$, $\phi_{34}$, and $\phi_V$.
$\epsilon_{12}$ is small, and we assume $\phi_{13}=\phi_{14}=0$,
i.e., the $\pi_3$ components of the $\eta$ and $\eta'$ arise only through
$\epsilon_{12}$, and $X$ has no $\pi_3$ component.

\section{Production mechanisms and amplitude structure}
\label{sec:amplitudes}

The reactions considered in this work probe the components
(\ref{eq:mix-components}) in different ways. We describe all
production amplitudes in terms of three building blocks, so that the
same mixing matrix enters every sector in a transparent way.

\paragraph{Quark-line connected amplitudes.}
If the quark and antiquark of the produced meson are connected to the
initial state or to the photon, the amplitude is proportional to the
corresponding flavor component of $P$, i.e., to $\Pi_P$, $X_P$, or
$Y_P$, with process-dependent couplings and SU(3)-breaking factors.
Examples are radiative transitions $V\to P\gamma$, two-photon decays,
the spacelike transition form factors, the spectator-dominated decays
$B^0_{(s)}\to J/\psi P$, and the singly OZI-suppressed (SOZI)
contributions to charmonium decays.

\paragraph{Disconnected amplitudes.}
If the quark-antiquark pair of the meson is created from gluons,
the amplitude couples to the flavor-singlet combination
\begin{equation}
 w_P(x)=\sqrt2\,X_P+x\,Y_P ,
 \label{eq:amp-singlet}
\end{equation}
where $x$ accounts for the SU(3)-breaking suppression of $s\bar s$
creation; $x=1$ in the SU(3) limit, in which $w_P/\sqrt3$ is the
$\eta_1$ component of $P$. This structure underlies the doubly
OZI-suppressed (DOZI) contributions in
$\chi_{cJ}\to PP$~\cite{Zhao:2005im,Zhao:2007ze} and
$J/\psi\to VP$, the gluon-mediated decays $J/\psi\to\gamma P$ and
$h_c\to\gamma P$, and a possible gluonic term in
$B^0_{(s)}\to J/\psi P$.

\paragraph{Direct coupling of $X_0$.}
In gluon-mediated processes, $X_0$ may in addition be produced
directly. Such a contribution is proportional to $Z_P$. Photons do not
couple to $X_0$ directly in our model; in electromagnetic processes,
$X_0$ acts only through the normalization of the quark-antiquark
components, $\Pi_P^2+X_P^2+Y_P^2=1-Z_P^2$.

Table~\ref{tab:amp-blocks} summarizes which building blocks enter
each sector. We first tested a universal direct coupling, i.e., the
replacement $w_P\to w_P+z\,Z_P$ with a common $z$ in all
gluon-mediated processes except $J/\psi\to VP$. The data do not determine $z$: it enters
multiplied by small disconnected strengths, or is absorbed by the
SU(3)-breaking parameters. A free $z$ runs to the boundary of its
range and improves the fit only marginally ($\Delta\chi^2=1.3$),
while $Z_{\eta'}^2$ is unchanged within its uncertainty
(Sec.~\ref{sec:systematics}). We therefore set $z=0$. Direct couplings
of $X_0$ are retained only in $J/\psi\to VP$, where they are required
by the data (Sec.~\ref{subsec:sector-vp}).

\begin{table*}[htbp]
\centering
\caption{Building blocks of the production amplitudes in the
individual sectors. ``Connected'' denotes amplitudes in which the
quark lines of the pseudoscalar are connected to the initial state or
to a photon; in charmonium decays these are the singly OZI-suppressed
(SOZI) amplitudes. They depend on $\Pi_P$, $X_P$, $Y_P$.
``Disconnected (DOZI)'' denotes doubly OZI-disconnected amplitudes, in
which, in addition, each final pseudoscalar couples separately through
the flavor-singlet combination~(\ref{eq:amp-singlet}); up to isospin
violation, they contribute only to isoscalar final states. ``Direct
$X_0$'' denotes a coupling proportional to $Z_P$. A dash indicates that
the contribution is not included in the model. The argument of $w_P$ is the SU(3)-breaking factor $x$ of
Eq.~(\ref{eq:amp-singlet}): $x=1$ in $J/\psi\to VP$, the common
factor $q$ defined below in the radiative and
$B$ decays, and $x_J$ in $\chi_{cJ}\to PP$.}
\label{tab:amp-blocks}
\renewcommand{\arraystretch}{1.15}
\begin{tabular}{lccc}
\hline\hline
Sector & connected (SOZI) & disconnected (DOZI) & direct $X_0$ \\
\hline
$V\to P\gamma$, $P\to V\gamma$, $K^*\to K\gamma$ & yes & -- & -- \\
$P\to\gamma\gamma$, $\gamma^*\gamma\to P$ & $f_n$, $f_s$ & -- & -- \\
$B^0_{(s)}\to J/\psi P$ & spectator $d\bar d$, $s\bar s$ & $r_B\,w_P(q)$ & -- \\
$J/\psi\to VP$ & $g$, $E$, $\epsilon_V$ & $r_V\,w_P(1)$ & $h_\omega$, $h_\phi$ \\
$J/\psi\to\gamma P$, $h_c\to\gamma P$ & -- & $w_P(q)$ & -- \\
$\chi_{cJ}\to PP$ & $N_J$, $x_J$ & $r_J\,w_P(x_J)$ & -- \\
\hline\hline
\end{tabular}
\end{table*}
The SU(3)-breaking parameters and the disconnected strengths are
process dependent and are fitted separately in each sector. Only the
mixing parameters of Sec.~\ref{subsec:mixing-scheme} are common to all
sectors, with one exception: the radiative decays $J/\psi\to\gamma P$
and $h_c\to\gamma P$ and the gluonic term in $B^0_{(s)}\to J/\psi P$
use a common SU(3)-breaking factor, $x=q$ in
Eq.~(\ref{eq:amp-singlet}).

\section{Data and sector analyses}
\label{sec:sectors}

All experimental values used in this work are taken from PDG Live~\cite{ParticleDataGroup:2026mpi}, except for the spacelike
transition form factors, which are taken from the original
publications. Partial widths are obtained as products of branching
fractions and total widths. The complete data set is listed 
in Tables~\ref{tab:rad-data}--\ref{tab:chic-data} and in the
Appendix~\ref{app:data}.

The sectors are discussed in the order of how directly they probe the
flavor composition of the $\eta$ and $\eta'$. For each sector we give
the experimental input, the amplitudes, and the description obtained
in the global fit of Sec.~\ref{sec:global}. All sectors are fitted simultaneously; 
only the mixing parameters of
Sec.~\ref{subsec:mixing-scheme} and the common factor $q$ of
Eq.~(\ref{eq:amp-singlet}) are shared.

\subsection{Radiative transitions of light mesons}
\label{subsec:sector-radiative}

Radiative transitions $V\to P\gamma$ and $P\to V\gamma$ constrain the
quark-flavor components of the pseudoscalars without involving
gluon-mediated production. In the constituent quark model with
$\omega$--$\phi$ mixing~\cite{Bramon:1997mf,Escribano:2007cd,Ambrosino:2009sc,Escribano:2026qnj,Bramon:2000fr}, the transition couplings are
\begin{align}
 g_{\rho^0P\gamma}&=g\left(\frac{\Pi_P}{3}+Z_qX_P\right),\nonumber\\
 g_{\omega P\gamma}&=g\left[c_V\left(\Pi_P+\frac{Z_qX_P}{3}\right)
     +\frac23\,r_mZ_s\,s_VY_P\right],\nonumber\\
 g_{\phi P\gamma}&=g\left[s_V\left(\Pi_P+\frac{Z_qX_P}{3}\right)
     -\frac23\,r_mZ_s\,c_VY_P\right],
 \label{eq:rad-couplings}
\end{align}
for $P=\pi^0,\eta,\eta'$, with $g_{\rho^+\pi^+\gamma}=g/3$. Here $g$
is the overall magnetic-dipole coupling of the radiative transitions
(not to be confused with the strong amplitude $g$ in $J/\psi\to VP$),
$r_m=\bar m/m_s$ is the ratio of constituent-quark masses, and $Z_q$
and $Z_s$ are the overlaps of the spatial wave functions of the
nonstrange and strange quark-antiquark components of $\eta^{(\prime)}$
with those of the vector mesons, relative to the pion, as introduced
in Ref.~\cite{Bramon:2000fr} and used in Ref.~\cite{Ambrosino:2009sc}. In earlier analyses with $Z_q=1$,
part of the reduction of the $\eta$ amplitudes was absorbed by an
$X_0$ admixture in the $\eta$. The strange-quark couplings enter only
through the product $r_mZ_s$; the ratio of the $K^*\to K\gamma$
widths,
\begin{equation}
 \frac{\Gamma(K^{*+}\to K^+\gamma)}{\Gamma(K^{*0}\to K^0\gamma)}
 =\left(\frac{2-r_m}{1+r_m}\right)^2
  \left(\frac{p_{\gamma}^{+}}{p_{\gamma}^{0}}\right)^3 ,
 \label{eq:rad-kstar}
\end{equation}
separates the two factors; $p_\gamma^{+}$ and $p_\gamma^{0}$ are the
photon momenta in the two decays. The power of 3 comes from the orbital 
angular momentum barrier for $\ell=1$. As stated in Sec.~\ref{sec:amplitudes}, the
additional state $X_0$ does not couple to photons; it enters only
through the normalization $\Pi_P^2+X_P^2+Y_P^2=1-Z_P^2$.

For a photon momentum $p_\gamma=(M_i^2-M_f^2)/(2M_i)$, the partial widths
are
\begin{align}
 \Gamma(V\to P\gamma)&=\frac{p_\gamma^3}{12\pi}|g_{VP\gamma}|^2,\nonumber\\
 \Gamma(P\to V\gamma)&=\frac{p_\gamma^3}{4\pi}|g_{VP\gamma}|^2 .
 \label{eq:rad-widths}
\end{align}
The fit uses the couplings reconstructed from the measured widths, with
uncertainties $\sigma_{|g|}=\tfrac12|g|\,\sigma_\Gamma/\Gamma$.
Table~\ref{tab:rad-data} compares the data with the final fit.
\begin{table}[htbp]
\centering
\caption{Radiative partial widths (keV) from PDG Live~\cite{ParticleDataGroup:2026mpi} and the values of
the global fit. Pulls are $(O^{\rm th}-O^{\rm exp})/\sigma$ for the
couplings. The channel $\eta'\to\rho^0\gamma$ is not included in the
fit (see text); its entry is a prediction.}
\label{tab:rad-data}
\renewcommand{\arraystretch}{1.12}
\begin{tabular}{lrrr}
\hline\hline
Channel & PDG Live & Fit & Pull \\
\hline
$\rho^0\to\eta\gamma$   & $44.3\pm3.1$  & 38.8  & $-1.84$ \\
$\rho^0\to\pi^0\gamma$  & $69.3\pm11.8$ & 80.5  & $+0.91$ \\
$\rho^+\to\pi^+\gamma$  & $66.4\pm7.4$  & 76.1  & $+1.26$ \\
$\omega\to\eta\gamma$   & $3.91\pm0.36$ & 3.68  & $-0.65$ \\
$\omega\to\pi^0\gamma$  & $723\pm24$    & 712   & $-0.47$ \\
$\phi\to\eta\gamma$     & $55.5\pm1.0$  & 55.0  & $-0.46$ \\
$\phi\to\eta'\gamma$    & $0.265\pm0.009$ & 0.271 & $+0.65$ \\
$\phi\to\pi^0\gamma$    & $5.65\pm0.21$ & 5.63  & $-0.11$ \\
$\eta'\to\omega\gamma$  & $4.74\pm0.20$ & 5.04  & $+1.50$ \\
$\eta'\to\rho^0\gamma$  & $55\pm2$      & (43.7) & -- \\
\hline
$K^{*+}/K^{*0}$ width ratio & $0.433\pm0.057$ & 0.433 & $0.00$ \\
\hline\hline
\end{tabular}
\end{table}

\paragraph{The channel $\eta'\to\rho^0\gamma$.}
The PDG mode $\eta'\to\rho^0\gamma$ is quoted ``including
nonresonant $\pi^+\pi^-\gamma$''~\cite{ParticleDataGroup:2026mpi},
i.e., it contains the contribution of the box anomaly, so that
its rate is not a pure $\rho$-pole quantity in the sense of
Eq.~(\ref{eq:rad-widths}). In a fit with this channel, the precise
ratio $\Gamma(\eta'\to\omega\gamma)/\Gamma(\eta'\to\rho^0\gamma)=
0.086\pm0.005$ can only be reproduced with a sizable isospin-violating
admixture, $\epsilon_{12}\simeq0.035$, as found in
Ref.~\cite{Escribano:2026qnj}. Without this channel, the radiative
data are described without any isospin violation. We therefore exclude
$\eta'\to\rho^0\gamma$ from the fit. The global fit predicts
$43.7$\,keV for the resonant part, about $20\%$ below the quoted
value; including the channel increases $\chi^2$ by 13 and lowers
$Z_{\eta'}^2$ from $0.121$ to $0.106$ (Sec.~\ref{sec:systematics}).

\paragraph{Results.}
The global fit describes the nine radiative widths and the $K^*$ ratio
with $\chi^2=9.4$. The largest deviation is $\rho^0\to\eta\gamma$
($-1.8\sigma$). The fitted parameters are $\phi_V=(3.34\pm0.08)^\circ$,
$Z_q=0.86\pm0.03$, $Z_s=0.82\pm0.05$, and $m_s/\bar m=1.24\pm0.07$,
in agreement with the KLOE analysis ($\phi_V=(3.32\pm0.09)^\circ$,
$m_s/\bar m=1.24\pm0.07$)~\cite{Ambrosino:2009sc}. Restricting the fit
to the data selection of KLOE, i.e., radiative transitions, the $K^*$
ratio, and the two-photon widths of Sec.~\ref{subsec:sector-tff},
gives $Z_{\eta'}^2=0.117^{+0.027}_{-0.025}$, in agreement with the
KLOE result $0.115\pm0.036$. The radiative sector provides the
largest single contribution to the evidence for a nonvanishing
$X_0$ admixture (Sec.~\ref{sec:global}).

Our code reproduces the four-state fit of Escribano and
Royo~\cite{Escribano:2026qnj} with their ten channels and
parametrization: we obtain $\chi^2=2.46$ compared with $2.1$, and the
mixing angles agree within $0.3^\circ$. The flavor direction of
that solution, $\alpha=9.3^\circ$, is not stable once the remaining
sectors are added. We do not use it to infer the nature of $X_0$.

\subsection{Two-photon widths and spacelike transition form factors}
\label{subsec:sector-tff}

\paragraph{Two-photon widths.}
The two-photon decays are governed by the axial anomaly. Since the
additional state $X_0$ does not couple to photons, the widths are
\begin{equation}
 \Gamma(P\to\gamma\gamma)=\frac{\alpha_{\rm em}^2M_P^3}{64\pi^3f_\pi^2}
 \left|\Pi_P+\frac53\,\frac{f_\pi}{f_n}\,X_P
 +\frac{\sqrt2}{3}\,\frac{f_\pi}{f_s}\,Y_P\right|^2 ,
 \label{eq:gg-width}
\end{equation}
with the nonstrange and strange decay constants $f_n$ and $f_s$ in
the convention $f_\pi=92.1$\,MeV, corresponding to $\sqrt2f_\pi=130.2$\,MeV in
the convention of Ref.~\cite{FlavourLatticeAveragingGroupFLAG:2024oxs}. We fit the ratios
$\Gamma(\eta^{(\prime)}\to\gamma\gamma)/\Gamma(\pi^0\to\gamma\gamma)$,
in which $\alpha_{\rm em}$ and $f_\pi$ cancel, using
$\Gamma(\pi^0\to\gamma\gamma)=7.72\pm0.12$\,eV,
$\Gamma(\eta\to\gamma\gamma)=0.515\pm0.018$\,keV, and
$\Gamma(\eta'\to\gamma\gamma)=4.34\pm0.14$\,keV~\cite{ParticleDataGroup:2026mpi}.
The two ratios alone cannot separate the decay constants from the
quark content. As in the KLOE analysis~\cite{Ambrosino:2009sc}, we
therefore constrain the decay constants by
$f_n/f_\pi=1.00\pm0.01$ and $f_s/f_\pi=1.352\pm0.007$. The two-photon
widths enter the fit only through Eq.~(\ref{eq:gg-width}); they are
not used a second time as the $Q^2=0$ normalization of the form
factors, which follows from the same parameters.

\paragraph{Form-factor data.}
The spacelike transition form factors $F_{P\gamma}(Q^2)$ of the
$\eta$ have been measured by CELLO (4 points), CLEO (8), and BaBar
(11) up to $Q^2\simeq35$\,GeV$^2$~\cite{CELLO:1990klc,CLEO:1997fho,BaBar:2011nrp},
those of the $\eta'$ by BESIII (18 points) up to
$Q^2\simeq5$\,GeV$^2$~\cite{BESIII:2026bks}. The BaBar data carry a
common normalization uncertainty of $2.9\%$, which is included as a
constrained nuisance parameter $k_{\rm BaBar}$.

\paragraph{Form-factor model.}
We describe each quark-flavor component by a Brodsky--Lepage-type
interpolation~\cite{Lepage:1980fj,Brodsky:1981rp,Feldmann:1998yc,Feldmann:1998sh},
\begin{align}
 F_{P\gamma}(Q^2)=\frac{1}{4\pi^2}\Bigg[&
 \frac{\Pi_P}{f_\pi}\,\frac{1}{1+Q^2/\Lambda_\pi^2}
 +\frac{5X_P}{3f_n}\,\frac{1}{1+Q^2/\Lambda_n^2(Q^2)}\nonumber\\
 &+\frac{\sqrt2\,Y_P}{3f_s}\,\frac{1}{1+Q^2/\Lambda_s^2(Q^2)}\Bigg],
 \label{eq:tff-model}
\end{align}
which reproduces the anomaly at $Q^2=0$. The scale parameters are
tied to the second Gegenbauer coefficients $a_2^{c}$ of the quark
distribution amplitudes,
\begin{equation}
 \Lambda_c^2(Q^2)=8\pi^2f_c^2\left[1+a_2^{c}(Q^2)\right],
 \qquad c=n,s ,
 \label{eq:tff-lambda}
\end{equation}
and $\Lambda_\pi^2=8\pi^2f_\pi^2$. For $Q^2\gg\Lambda_c^2$ each
component then approaches the leading-order perturbative result~\cite{Lepage:1980fj,Feldmann:1998yc,Kroll:2012gsh} for a
distribution amplitude truncated after the second Gegenbauer term,
\begin{align}
 Q^2F_{P\gamma}(Q^2)\to{}& 2f_\pi\Pi_P
 +\frac{10}{3}f_nX_P\left[1+a_2^{n}(Q^2)\right]\nonumber\\
 &+\frac{2\sqrt2}{3}f_sY_P\left[1+a_2^{s}(Q^2)\right].
 \label{eq:tff-asymptotic-new}
\end{align}
The coefficients evolve at leading order as
\begin{equation}
 a_2(Q^2)=a_2(\mu_0^2)\left[\frac{\alpha_s(Q^2)}{\alpha_s(\mu_0^2)}\right]^{\gamma_2^{(0)}/\beta_0},
 \qquad \frac{\gamma_2^{(0)}}{\beta_0}=\frac{50}{81},
 \label{eq:a2-evol}
\end{equation}
with the one-loop anomalous dimension $\gamma_2^{(0)}=50/9$ and
$\beta_0=11-2n_f/3=9$ for $n_f=3$, $\mu_0=1$\,GeV, using the one-loop coupling with $n_f=3$,
normalized to $\alpha_s(2\,{\rm GeV})=0.30$ and frozen below
$\mu_0$. Lattice QCD gives $a_2^\pi=0.116^{+0.019}_{-0.020}$ at
$2$\,GeV~\cite{RQCD:2019osh}, i.e., $a_2^\pi\simeq0.14$ at $1$\,GeV.
We use $a_2^{n}=a_2^{s}=0.14\pm0.04$ at $\mu_0$ as a prior; the
kaon value of the same calculation,
$a_2^K=0.106^{+0.015}_{-0.016}$~\cite{RQCD:2019osh}, indicates that
SU(3) breaking of $a_2$ is small. The additional state does not
contribute to Eq.~(\ref{eq:tff-model}); it affects the form factors
only through the normalization of $\Pi_P,X_P,Y_P$. A parametrization with four free shape coefficients is used as a
systematic variation (Sec.~\ref{sec:systematics}).

\begin{figure*}[t]
 \centering
 \includegraphics[width=0.92\textwidth]{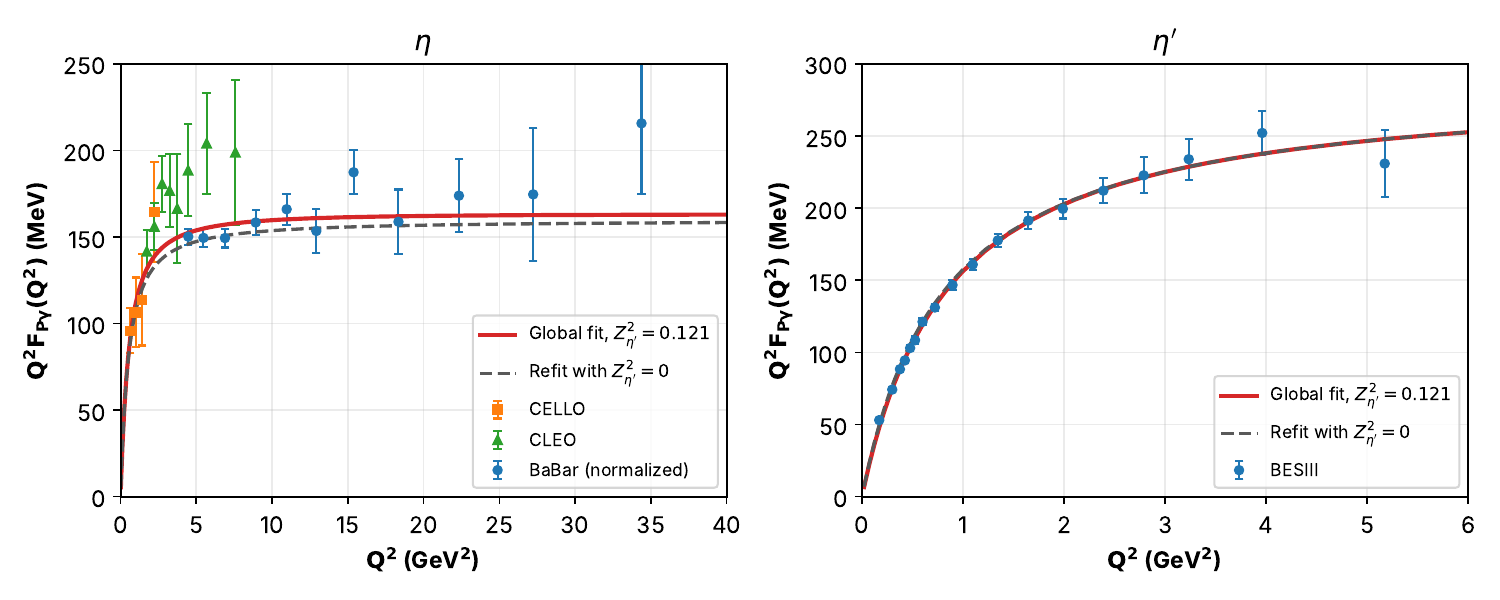}
 \caption{Spacelike transition form factors of the $\eta$ (left) and
 $\eta'$ (right), displayed as $Q^2F_{P\gamma}(Q^2)$. The BaBar data
 are divided by the fitted normalization $k_{\rm BaBar}=0.955$.
 Solid: global fit, Eqs.~(\ref{eq:tff-model}) and
 (\ref{eq:tff-lambda}); dashed: refit with $Z_{\eta'}^2=0$, in which
 the Gegenbauer coefficients move to $a_2^{n}=0.03$ and
 $a_2^{s}=0.06$.}
 \label{fig:tff}
\end{figure*}

\paragraph{Results.}
The fitted decay constants remain at their constraints,
$f_n/f_\pi=0.991\pm0.009$ and $f_s/f_\pi=1.351\pm0.007$. The fit
yields $\Gamma(\eta\to\gamma\gamma)=0.520$\,keV and
$\Gamma(\eta'\to\gamma\gamma)=4.05$\,keV; the latter lies
$1.9\sigma$ below the measured ratio to the $\pi^0$ width.

The 41 form-factor points are described with $\chi^2=43.1$
(CELLO 1.3, CLEO 15.4, BaBar 10.4, BESIII 16.0), and the
normalization and $a_2$ constraints add 2.6. The fitted coefficients,
\begin{equation}
 a_2^{n}(1\,{\rm GeV})=0.150\pm0.027,\qquad
 a_2^{s}(1\,{\rm GeV})=0.127\pm0.037,
\end{equation}
agree with the lattice value; without the prior one obtains
$a_2^{n}=0.156\pm0.036$, i.e., the data alone select the lattice
value for the nonstrange component, whereas $a_2^{s}=0.05\pm0.10$ is
poorly constrained. The BaBar normalization is
$k_{\rm BaBar}=0.955\pm0.022$. The curves in Fig.~\ref{fig:tff}
approach $Q^2F_{\eta\gamma}=159$\,MeV and $Q^2F_{\eta'\gamma}=278$\,MeV
for $Q^2\to\infty$; at $Q^2=10$\,GeV$^2$ they are $160$ and
$265$\,MeV.

\paragraph{Sensitivity to the additional state.}
At $Q^2=0$ the form factors are fixed by the two-photon widths, and
at large $Q^2$ by $f_nX_P$ and $f_sY_P$. With $f_n$ and $f_s$
constrained, the height of the plateau measures the quark content
$1-Z_P^2$, provided $a_2$ is known. This is the origin of the
sensitivity. If $Z_{\eta'}^2$ is set to zero, the larger quark
content must be compensated by smaller Gegenbauer coefficients,
$a_2^{n}=0.03$ and $a_2^{s}=0.06$ (dashed curves in
Fig.~\ref{fig:tff}). The form-factor $\chi^2$ then increases by
$20.3$, of which $10.8$ come from the data (mainly CLEO and BESIII)
and $9.5$ from the lattice constraint. The two-photon widths alone
slightly favor a smaller admixture ($\Delta\chi^2=-2.9$ at
$Z_{\eta'}^2=0$), driven by $\eta'\to\gamma\gamma$.

The form-factor sector therefore contributes to the evidence for
$X_0$ only in combination with an external determination of $a_2$.
With free scale parameters $\Lambda_n,\Lambda_s$ the fit gives
$Z_{\eta'}^2=0.112\pm0.019$, with free $a_2$
$Z_{\eta'}^2=0.116\pm0.020$, compatible with the main result, but the
form factors then add little to the significance
(Sec.~\ref{sec:global}).

\paragraph{Limitations.}
Eq.~(\ref{eq:tff-asymptotic-new}) is a leading-order relation. At
next-to-leading order the hard-scattering kernel reduces the
asymptotic term by the factor $1-5\alpha_s/(3\pi)$, about $15\%$ at
$Q^2=5$\,GeV$^2$. Including only this factor, the data require
$a_2^{n}\simeq0.45$, in conflict with the lattice value; with the
lattice prior the $\chi^2$ increases by 32 and $Z_{\eta'}^2$ drops to
$0.04$. A consistent next-to-leading-order description requires the
$a_2$ correction of the hard kernel, power corrections at
$Q^2\lesssim5$\,GeV$^2$, and, for the flavor-singlet combination, the
two-gluon distribution amplitude, which mixes with the quark
distribution amplitude under evolution and enters the transition form
factors at order
$\alpha_s$~\cite{Kroll:2012gsh,Agaev:2014wna}. These
effects are of the same size as the $X_0$ effect on the plateau. We
therefore treat the leading-order description with the lattice prior
as a model assumption and quote the significance with and without the
form factors (Sec.~\ref{sec:global}).

\subsection{$B$-meson decays to $J/\psi P$}
\label{subsec:sector-B}

In the decays $\bar B^0\to J/\psi P$ and $\bar B_s\to J/\psi P$, the
weak transition $b\to c\bar c d$ ($c\bar c s$) produces a light quark
that combines with the spectator antiquark. In this spectator picture
the light meson is formed from a $d\bar d$ or $s\bar s$ pair, and the
amplitudes project onto the corresponding flavor components. We allow
in addition a small gluonic term with the singlet
combination of Eq.~(\ref{eq:amp-singlet}),
\begin{align}
 \mathcal A(\bar B^0\to J/\psi P)&\propto D_P=\frac{X_P-\Pi_P}{\sqrt2}
   +r_B\,w_P(q),\nonumber\\
 \mathcal A(\bar B_s\to J/\psi P)&\propto S_P=Y_P+r_B\,w_P(q),
 \label{eq:B-amp}
\end{align}
where $q$ is the SU(3)-breaking factor of the gluon vertex determined
in Sec.~\ref{subsec:sector-gammaP}. Here $D_P$ and $S_P$ are the amplitudes for the $d\bar d$ and $s\bar s$
pairs produced in $b\to c\bar c d$ and $b\to c\bar c s$ to form the
pseudoscalar $P$; the first terms follow from
$d\bar d=(\eta_{\rm NS}-\pi_3)/\sqrt2$, the second is the gluonic
contribution. The branching fractions are
normalized absolutely to the Cabibbo-related decays with the same
weak vertex,
\begin{align}
 \mathcal B(\bar B^0\to J/\psi P)&=N_d\left[\frac{p(\bar B^0\to J/\psi P)}
   {p(\bar B_s\to J/\psi\bar K^0)}\right]^3D_P^2,\nonumber\\
 \mathcal B(\bar B_s\to J/\psi P)&=N_s\left[\frac{p(\bar B_s\to J/\psi P)}
   {p(\bar B^0\to J/\psi K^0)}\right]^3S_P^2,
 \label{eq:B-rates}
\end{align}
where $N_d$ is the branching fraction of $\bar B_s\to J/\psi\bar K^0$,
taken as twice that of $B_s\to J/\psi K_S$, and $N_s$ that of
$B^0\to J/\psi K^0$. Both
normalizations are fit parameters constrained by their measured values,
with an additional $10\%$ uncertainty for SU(3)-breaking form-factor
effects and lifetime differences. The $p^3$ dependence corresponds to
the $P$-wave dominance assumed for all channels.

The spectator picture can be tested directly. For the $\pi^0$, the
$d\bar d$ component is $-1/\sqrt2$, so the ratio of the
phase-space-corrected branching fractions of $\bar B^0\to J/\psi\pi^0$
and $\bar B_s\to J/\psi\bar K^0$ should be $1/2$. The data give $0.463\pm0.041$.

\begin{table}[htbp]
\centering
\caption{$B$-meson decays to $J/\psi P$: PDG Live values and global
fit. Branching fractions of $B^0$ in units of $10^{-5}$, of $B_s$ in
units of $10^{-4}$. The last two rows are the normalizations $N_d$
($10^{-5}$) and $N_s$ ($10^{-4}$) of Eq.~(\ref{eq:B-rates}), including
the additional $10\%$ uncertainty. $B_s\to J/\psi\pi^0$ is not
included in the fit.}
\label{tab:B-data}
\renewcommand{\arraystretch}{1.12}
\begin{tabular}{lrrr}
\hline\hline
Channel & PDG Live & Fit & Pull \\
\hline
$B^0\to J/\psi\pi^0$   & $1.73\pm0.09$ & 1.80 & $+0.77$ \\
$B^0\to J/\psi\eta$    & $1.23\pm0.19$ & 0.89 & $-1.81$ \\
$B^0\to J/\psi\eta'$   & $0.59\pm0.12$ & 0.37 & $-1.86$ \\
$B_s\to J/\psi\eta$    & $4.45\pm0.25$ & 4.31 & $-0.56$ \\
$B_s\to J/\psi\eta'$   & $3.53\pm0.22$ & 3.68 & $+0.67$ \\
$B_s\to J/\psi\pi^0$   & $<0.121$      & $\approx0$ & -- \\
\hline
$N_d$ & $3.84\pm0.48$ & 3.76 & $-0.16$ \\
$N_s$ & $8.91\pm0.92$ & 8.77 & $-0.16$ \\
\hline\hline
\end{tabular}
\end{table}

\paragraph{Results.}
The results are listed in Table~\ref{tab:B-data}; the sector
contributes $\chi^2=8.1$. The gluonic term is small,
$r_B=-0.031\pm0.015$, i.e., a correction of a few percent to the
$\eta'$ amplitudes, in support of the spectator picture. The $B_s$
decays measure the strange components and are well described. Both
$B^0\to J/\psi\eta$ and $B^0\to J/\psi\eta'$ lie below the data by
$1.8\sigma$. The phase-space-corrected ratio
$\mathcal B(B^0\to J/\psi\eta)/\mathcal B(B^0\to J/\psi\pi^0)$ measures
$X_\eta^2$ directly and gives $0.78\pm0.13$, whereas the fit gives $0.54$
($X_\eta^2=0.56$); even without an additional state, $X_\eta^2$ cannot
exceed $\cos^2\phi_P\simeq0.6$ for the established mixing angle. This
deviation is therefore unrelated to $X_0$. If $Z_{\eta'}^2$ is set to
zero, the $\chi^2$ of the $B$ sector decreases by $2.1$; the sector
thus slightly disfavors a nonvanishing admixture.
LHCb obtained $Z_{\eta'}^2=0.222\pm0.055$ from the ratios
$\mathcal B(J/\psi\eta')/\mathcal B(J/\psi\eta)$ in $B^0$ and $B_s$
decays, neglecting gluon-mediated amplitudes~\cite{LHCb:2025sgp}. With
this assumption ($r_B=0$), our fit gives $Z_{\eta'}^2=0.131$, and the
$B$ sector strengthens the evidence ($\Delta\chi^2=68.0$ instead of
$53.5$ for $Z_{\eta'}^2=0$). With the gluonic term, the deficit of the
$\eta'$ rates is shared between $r_B$ and the admixture, and the sector
becomes neutral. The difference to LHCb thus reflects the treatment of
the gluonic amplitude, not a tension in the data. LHCb also reports a
sizable SU(3) breaking between $B^0$ and $B_s$ decays, consistent with
our variant with separate gluonic terms (Sec.~\ref{sec:systematics}).

\subsection{Radiative decays $J/\psi\to\gamma P$ and $h_c\to\gamma P$}
\label{subsec:sector-gammaP}

In the radiative decays $J/\psi\to\gamma P$ and $h_c\to\gamma P$, the
pseudoscalar is produced from two gluons. With the singlet
combination of Eq.~(\ref{eq:amp-singlet}),
\begin{align}
 \mathcal B(J/\psi\to\gamma P)&=N_\gamma\,p_\gamma^3\,w_P^2(q),\nonumber\\
 \mathcal B(h_c\to\gamma P)&=N_h\,p_\gamma^3\,w_P^2(q),
 \label{eq:gammaP}
\end{align}
with the common SU(3)-breaking factor $q$ introduced in
Sec.~\ref{sec:amplitudes} and separate normalizations. 
A direct coupling of $X_0$ is not included (Sec.~\ref{sec:amplitudes}).

The decay $J/\psi\to\gamma\pi^0$ requires a separate treatment. The
gluonic amplitude is proportional to $w_{\pi^0}$ and thus to isospin
violation. In addition, the vector-meson-dominance (VMD) contribution
$J/\psi\to\rho^0\pi^0\to\gamma\pi^0$ is present. We estimate it from
the rate of $J/\psi\to\rho^0\pi^0$ predicted by the $J/\psi\to VP$
model of Sec.~\ref{subsec:sector-vp},
\begin{equation}
 \mathcal B_{\rm VMD}=k_V^2\,\frac{\alpha_{\rm em}}{f_\rho^2/4\pi}
 \left[\frac{p(J/\psi\to\gamma\pi^0)}{p(J/\psi\to\rho^0\pi^0)}\right]^3
 \mathcal B(J/\psi\to\rho^0\pi^0),
 \label{eq:gammapi0-vmd}
\end{equation}
with $f_\rho^2/4\pi=2.0$ and a normalization factor
$k_V=1.00\pm0.15$, and add it to the gluonic amplitude with a relative
phase $\delta_\gamma$.

\begin{table}[htbp]
\centering
\caption{Radiative charmonium decays to light pseudoscalars (units of
$10^{-3}$): PDG Live values and global fit.}
\label{tab:gammaP-data}
\renewcommand{\arraystretch}{1.12}
\begin{tabular}{lrrr}
\hline\hline
Channel & PDG Live & Fit & Pull \\
\hline
$J/\psi\to\gamma\eta$    & $1.09\pm0.013$  & 1.091 & $+0.08$ \\
$J/\psi\to\gamma\eta'$   & $5.28\pm0.06$   & 5.275 & $-0.08$ \\
$J/\psi\to\gamma\pi^0$   & $0.0339\pm0.0008$ & 0.0339 & $0.00$ \\
$h_c\to\gamma\eta$       & $0.38\pm0.06$   & 0.30 & $-1.38$ \\
$h_c\to\gamma\eta'$      & $1.41\pm0.15$   & 1.51 & $+0.68$ \\
$h_c\to\gamma\pi^0$      & $<0.005$        & 0.0002 & -- \\
\hline\hline
\end{tabular}
\end{table}

\paragraph{Results.}
The two $J/\psi$ rates determine $N_\gamma$ and
\begin{equation}
 q=0.752\pm0.016 ,
\end{equation}
i.e., the creation of $s\bar s$ pairs from gluons is suppressed by
about $25\%$, numerically close to $f_n/f_s=0.74$. The $J/\psi$ data are
therefore reproduced exactly and do not by themselves constrain the
mixing. The $h_c$ decays test the same vertex with an independent
normalization: the predicted ratio
$\mathcal B(h_c\to\gamma\eta)/\mathcal B(h_c\to\gamma\eta')=0.20$
agrees with the measured value $0.27\pm0.05$ within $1.5\sigma$.

In $J/\psi\to\gamma\pi^0$, the VMD term accounts for about $80\%$ of the
measured rate, the gluonic term for about $2\%$; the remainder is
interference, whose phase is not determined
($\cos\delta_\gamma=0.7\pm1.2$). This channel is therefore described
exactly but does not constrain the isospin-violating mixing parameter
$\epsilon_{12}$. A constraint on $\epsilon_{12}$ comes from the upper
limit on $h_c\to\gamma\pi^0$, where no VMD contribution is expected;
the fit value lies about a factor 30 below the limit.

The sector contributes $\chi^2=2.4$ and is insensitive to the additional
state: fixing $Z_{\eta'}^2=0$ changes its $\chi^2$ by $+0.4$. The
reason is that a change of the quark content of the $\eta'$ is
compensated by $q$. The sector nevertheless fixes $q$, which enters the
gluonic terms of the $B$ decays.

\subsection{Hadronic decays $J/\psi\to VP$}
\label{subsec:sector-vp}

The decays $J/\psi\to VP$ proceed through three gluons (strong
amplitude $g$) or a virtual photon (electromagnetic amplitude
$E=e\,{\rm e}^{i\delta}$, in units of $g$). We use the
parametrization of Refs.~\cite{Bramon:1997mf,Escribano:2007cd}
with SU(3) breaking $\epsilon_V$ in the strong amplitude for each strange
quark, a doubly disconnected amplitude $r_V$, which couples to the
singlet combination $w_P\equiv w_P(1)$ of Eq.~(\ref{eq:amp-singlet}),
and direct production amplitudes $h_\omega$, $h_\phi$ of the
additional state together with an $\omega$ or a $\phi$, in units of $g$
(Sec.~\ref{sec:amplitudes}). For $P=\eta,\eta'$,
\begin{align}
 \mathcal M(\rho^0P)&=3E\,X_P,\nonumber\\
 \mathcal M(\omega P)&=(g+E)X_P+\sqrt2\,r_Vg\,w_P+h_\omega g\,Z_P,\nonumber\\
 \mathcal M(\phi P)&=\left[g(1-2\epsilon_V)-2E\right]Y_P\nonumber\\
 &\quad+r_Vg(1-\epsilon_V)\,w_P+h_\phi g\,Z_P,
 \label{eq:vp-eta}
\end{align}
and for the remaining channels
\begin{align}
 \mathcal M(\rho\pi)&=g+E,\qquad \mathcal M(\omega\pi^0)=3E,\nonumber\\
 \mathcal M(K^{*+}K^-)&=g(1-\epsilon_V)+E(2-\epsilon_V),\nonumber\\
 \mathcal M(K^{*0}\bar K^0)&=g(1-\epsilon_V)-E(1+\epsilon_V).
 \label{eq:vp-other}
\end{align}
The branching fractions are $N_Vp^3|\mathcal M|^2$, multiplied by 3
for $\rho\pi$ and by 2 for $K^*\bar K+{\rm c.c.}$ Here $\epsilon_V$ denotes
SU(3) breaking;
the small $\omega$--$\phi$ mixing is absorbed into $\epsilon_V$ and $r_V$.

The isospin-violating decay $J/\psi\to\phi\pi^0$ is an exception. Its
amplitude arises from the $\omega$ admixture in the $\phi$,
\begin{equation}
 \mathcal M(\phi\pi^0)=\sin\phi_V\,\mathcal M(\omega\pi^0)
 +\cos\phi_V\,\mathcal M(\phi_s\pi^0),
 \label{eq:vp-phipi0}
\end{equation}
where $\mathcal M(\omega\pi^0)$ now includes the isospin-violating
terms of Eq.~(\ref{eq:vp-eta}) with $P=\pi^0$, and
$\mathcal M(\phi_s\pi^0)$ is the second line of Eq.~(\ref{eq:vp-eta})
for $P=\pi^0$. Two solutions of an interference analysis are quoted
for this mode, $(2.94\pm0.24)\times10^{-6}$ and
$(0.124\pm0.050)\times10^{-6}$~\cite{ParticleDataGroup:2026mpi}.
Since they are mutually exclusive, $J/\psi\to\phi\pi^0$ is not
included in the main fit; both solutions are used as systematic
variations.

The data and the fit results are compared in Table~\ref{tab:vp-data}.
\begin{table}[htbp]
\centering
\caption{$J/\psi\to VP$ branching fractions ($10^{-3}$): PDG Live
values and global fit. The entry for $\phi\pi^0$ ($10^{-6}$) is a
prediction; the two experimental solutions are given in the text.}
\label{tab:vp-data}
\renewcommand{\arraystretch}{1.12}
\begin{tabular}{lrrr}
\hline\hline
Channel & PDG Live & Fit & Pull \\
\hline
$\rho\pi$              & $18.8\pm1.2$    & 18.63 & $-0.14$ \\
$\rho^0\eta$           & $0.193\pm0.023$ & 0.190 & $-0.13$ \\
$\rho^0\eta'$          & $0.081\pm0.008$ & 0.090 & $+1.06$ \\
$\omega\pi^0$          & $0.45\pm0.05$   & 0.378 & $-1.43$ \\
$\omega\eta$           & $1.74\pm0.20$   & 1.714 & $-0.13$ \\
$\omega\eta'$          & $0.189\pm0.018$ & 0.189 & $-0.01$ \\
$\phi\eta$             & $0.74\pm0.06$   & 0.732 & $-0.13$ \\
$\phi\eta'$            & $0.46\pm0.05$   & 0.463 & $+0.06$ \\
$K^{*+}K^-+{\rm c.c.}$ & $6.0\pm0.9$     & 6.17  & $+0.18$ \\
$K^{*0}\bar K^0+{\rm c.c.}$ & $4.2\pm0.4$ & 4.32  & $+0.30$ \\
\hline
$\phi\pi^0$ ($10^{-6}$) & 2.94 or 0.124 & (0.89) & -- \\
\hline\hline
\end{tabular}
\end{table}

\paragraph{Results.}
The ten channels are described with $\chi^2=3.4$
(Table~\ref{tab:vp-data}). The parameters are $\epsilon_V=0.29\pm0.04$,
$r_V=-0.43\pm0.19$, $e=0.086\pm0.004$, and $\delta=(-61\pm17)^\circ$.
The value $\mathcal B(J/\psi\to\phi\eta')=(4.6\pm0.5)\times10^{-4}$
is decisive for this sector. It is the PDG average of four
measurements, which are mutually inconsistent ($\chi^2=14$); its
uncertainty includes a scale factor of $2.2$. For the $\eta'$ the
disconnected amplitude dominates, since $w_{\eta'}$ is large; in the
$\phi\eta'$ amplitude the connected, disconnected, and direct terms
are $0.25+0.11i$, $-0.48$, and $-0.14$ (in units of $g$).

The direct couplings are individually poorly determined,
$h_\omega=0.37\pm1.21$ and $h_\phi=-0.40\pm0.57$, owing to their
correlation with each other and with $r_V$ ($|\rho|\ge0.99$). Jointly,
however, they are required: with $h_\omega=h_\phi=0$ the total $\chi^2$
increases by 49, mainly from $\phi\eta'$ (pull $-4.7$), $\rho\pi$
($-3.2$), and $K^{*0}\bar K^0$ ($+3.1$), while $Z_{\eta'}^2=0.127$ is
almost unchanged. The interpretation
is that the large $\phi\eta'$ rate does not allow a reduction of the
quark content of the $\eta'$ without a compensating direct production
of $X_0$. The sector itself is nearly neutral with respect to the
admixture: if $Z_{\eta'}^2$ is set to zero, its $\chi^2$ increases by
only $4.3$, and omitting it from the global fit changes the
significance from $6.5\sigma$ to $6.2\sigma$ (Sec.~\ref{sec:global}).

The fit predicts $\mathcal B(J/\psi\to\phi\pi^0)=0.89\times10^{-6}$,
between the two experimental solutions. Including the small (large)
solution increases $\chi^2$ by $5.2$ ($14.1$) and gives
$Z_{\eta'}^2=0.114$ ($0.106$). In both cases the isospin-violating mixing parameter increases, to
$\epsilon_{12}=0.018$ for the small and $0.030$ for the large
solution, since $J/\psi\to\phi\pi^0$ is directly sensitive to the
small isospin-zero components of the $\pi^0$; the $\omega$
admixture of the $\phi$ contributes as well but is fixed by $\phi_V$.
The data thus prefer the small solution.

\subsection{Decays $\chi_{cJ}\to PP$}
\label{subsec:sector-chic}

\paragraph{Amplitudes.}
The decays $\chi_{c0,2}\to PP$ are described by the SOZI/DOZI
parametrization of Zhao~\cite{Zhao:2005im,Zhao:2007ze}. In the basis
$(\pi_3,\eta_{NS},\eta_S,X_0)$, the reduced amplitudes are
$\mathcal M_J(PP')=\mathbf p^{T}\mathcal A_J\,\mathbf p'$, where
$\mathbf p=(\Pi_P,X_P,Y_P,Z_P)^T$ is the corresponding row of the
mixing matrix and
\begin{align}
 \mathcal A_J&={\rm diag}(1,1,x_J^2,0)+r_J\,\mathbf w_J\mathbf w_J^{T},\nonumber\\
 \mathbf w_J&=(0,\sqrt2,x_J,0)^T .
 \label{eq:chic-A}
\end{align}
The first term is the singly OZI-suppressed (SOZI) amplitude, in which
$x_J$ is the amplitude for creating an $s\bar s$ pair relative to a
$u\bar u$ or $d\bar d$ pair ($x_J=1$ in the SU(3) limit); the $K\bar K$
rate is thus proportional to $x_J^2$, and the $\eta_S\eta_S$ amplitude
to $x_J^2$. The second term
is the doubly OZI-suppressed (DOZI) amplitude with the singlet
combination $w_P(x_J)=\mathbf w_J^T\mathbf p$ of
Eq.~(\ref{eq:amp-singlet}). The parameter $r_J$ is the ratio of the
DOZI to the SOZI amplitude, separately for $J=0$ and $J=2$ ($r_0$,
$r_2$); $r_J=0$ corresponds to the absence of DOZI contributions. 
The state $X_0$ does not couple directly
(Sec.~\ref{sec:amplitudes}). The branching fractions are
\begin{align}
 \mathcal B_J(\pi\pi)&=\tfrac32N_JF_J(p),\nonumber\\
 \mathcal B_J(K^+K^-)&=2\,\mathcal B_J(K_SK_S)=N_Jx_J^2F_J(p),\nonumber\\
 \mathcal B_J(PP')&=c\,N_JF_J(p)\,\mathcal M_J^2(PP'),
 \label{eq:chic-rates}
\end{align}
with $c=\tfrac12$ for identical particles and $c=1$ otherwise. For
$\chi_{c0}$ we use $F_0(p)=p$; for $\chi_{c2}$ the $D$-wave barrier
\begin{equation}
 F_2(p)=\frac{p^5}{9+3(pR)^2+(pR)^4},\qquad R=3\ {\rm GeV}^{-1}.
 \label{eq:chic-barrier}
\end{equation}
The isospin-violating decays $\chi_{c0}\to\pi^0\eta^{(\prime)}$ follow
from the same matrix with $\mathbf p=\pi^0$ and enter as upper limits.
For the $P$-wave decays $J/\psi\to VP$ and $B\to J/\psi P$ we use
$p^3$; replacing it by the corresponding Blatt--Weisskopf form with
$R=1.5$--$5$\,GeV$^{-1}$ increases $\chi^2$ by 6--7, almost entirely in
$J/\psi\to VP$, and changes $Z_{\eta'}^2$ by $0.003$
(Table~\ref{tab:systematics}).

The channel $\chi_{c0}\to\eta\eta'$ illustrates the sensitivity. Since
the rows of the mixing matrix are orthogonal, the SOZI amplitude is
\begin{equation}
 \mathcal M_0^{\rm SOZI}(\eta\eta')=(x_0^2-1)\,Y_\eta Y_{\eta'}
 -Z_\eta Z_{\eta'} .
 \label{eq:chic-etaetap}
\end{equation}
It vanishes in the SU(3) limit for two-state mixing. The small
measured rate thus constrains a combination of SU(3) breaking and the
$X_0$ admixture; the DOZI amplitude can partly compensate either.

\begin{table}[htbp]
\centering
\caption{$\chi_{cJ}$ decays (units of $10^{-3}$): PDG Live values and
global fit. Upper limits are at $90\%$ confidence level.}
\label{tab:chic-data}
\renewcommand{\arraystretch}{1.10}
\begin{tabular}{lrrr}
\hline\hline
Channel & PDG Live & Fit & Pull \\
\hline
$\chi_{c0}\to\pi\pi$       & $8.76\pm0.26$  & 8.50  & $-0.99$ \\
$\chi_{c0}\to\eta\eta$     & $2.94\pm0.22$  & 2.98  & $+0.20$ \\
$\chi_{c0}\to\eta\eta'$    & $0.089\pm0.011$ & 0.083 & $-0.53$ \\
$\chi_{c0}\to\eta'\eta'$   & $2.11\pm0.12$  & 2.07  & $-0.38$ \\
$\chi_{c0}\to K^+K^-$      & $6.15\pm0.19$  & 6.33  & $+0.96$ \\
$\chi_{c0}\to K_SK_S$      & $3.08\pm0.18$  & 3.16  & $+0.47$ \\
$\chi_{c0}\to\pi^0\eta$    & $<0.17$        & $10^{-6}$ & -- \\
$\chi_{c0}\to\pi^0\eta'$   & $<1.1$         & $10^{-5}$ & -- \\
$\chi_{c2}\to\pi\pi$       & $2.33\pm0.06$  & 2.30  & $-0.44$ \\
$\chi_{c2}\to\eta\eta$     & $0.54\pm0.04$  & 0.52  & $-0.51$ \\
$\chi_{c2}\to\eta\eta'$    & $0.021\pm0.005$ & 0.016 & $-1.02$ \\
$\chi_{c2}\to\eta'\eta'$   & $0.045\pm0.006$ & 0.043 & $-0.32$ \\
$\chi_{c2}\to K^+K^-$      & $1.16\pm0.05$  & 1.17  & $+0.22$ \\
$\chi_{c2}\to K_SK_S$      & $0.52\pm0.04$  & 0.59  & $+1.63$ \\
\hline\hline
\end{tabular}
\end{table}

\paragraph{Results.}
The twelve $PP$ channels are described with $\chi^2=6.9$
(Table~\ref{tab:chic-data}). The parameters are
\begin{align}
 \chi_{c0}:&\quad r_0=-0.012\pm0.012,\quad x_0=1.079\pm0.013,\nonumber\\
 \chi_{c2}:&\quad r_2=-0.231\pm0.008,\quad x_2=0.894\pm0.015 .
\end{align}
For $\chi_{c0}$ the DOZI amplitude is compatible with zero, and the
strange-quark amplitude is slightly enhanced ($x_0>1$); for $\chi_{c2}$ a sizable
negative DOZI amplitude and a suppression of strange quarks are
required. The predicted isospin-violating rates lie several orders of
magnitude below the limits.

The sector is almost insensitive to the additional state: fixing
$Z_{\eta'}^2=0$ increases its $\chi^2$ by only $1.4$, the change in
Eq.~(\ref{eq:chic-etaetap}) being absorbed by $r_0$, which moves to
$-0.056$.

\section{Global fit}
\label{sec:global}

\subsection{Fit and quality}
\label{subsec:global-fit}

All sectors of Sec.~\ref{sec:sectors} are fitted simultaneously. The
data set comprises 85 measurements, 8 external constraints (the decay
constants $f_n$, $f_s$, the VMD normalization $k_V$, the $B$-decay
normalizations $N_d$, $N_s$, the BaBar normalization, and the lattice
values of $a_2^{n}$, $a_2^{s}$), and 3 upper limits, which enter only
if a prediction exceeds them. There are 35 free parameters: the five
mixing parameters $\epsilon_{12}$, $\phi_{23}$, $\phi_{24}$,
$\phi_{34}$, $\phi_V$ and 30 sector parameters. The $\chi^2$ is
minimized with a trust-region least-squares algorithm from multiple
starting points. No parameter is at a boundary.

The minimum is $\chi^2=80.4$ for 58 degrees of freedom. Its
distribution was determined by a parametric bootstrap: 1000 pseudo-data
sets were generated from the best-fit predictions with the
experimental uncertainties and refitted. A $\chi^2$ of 80.4 or larger
occurs in $(4.0\pm0.6)\%$ of the replicas; the mean of the
distribution is $61.0$.

\subsection{The admixture of $X_0$}
\label{subsec:global-z2}

\begin{figure}[t]
 \centering
 \includegraphics[width=0.95\linewidth]{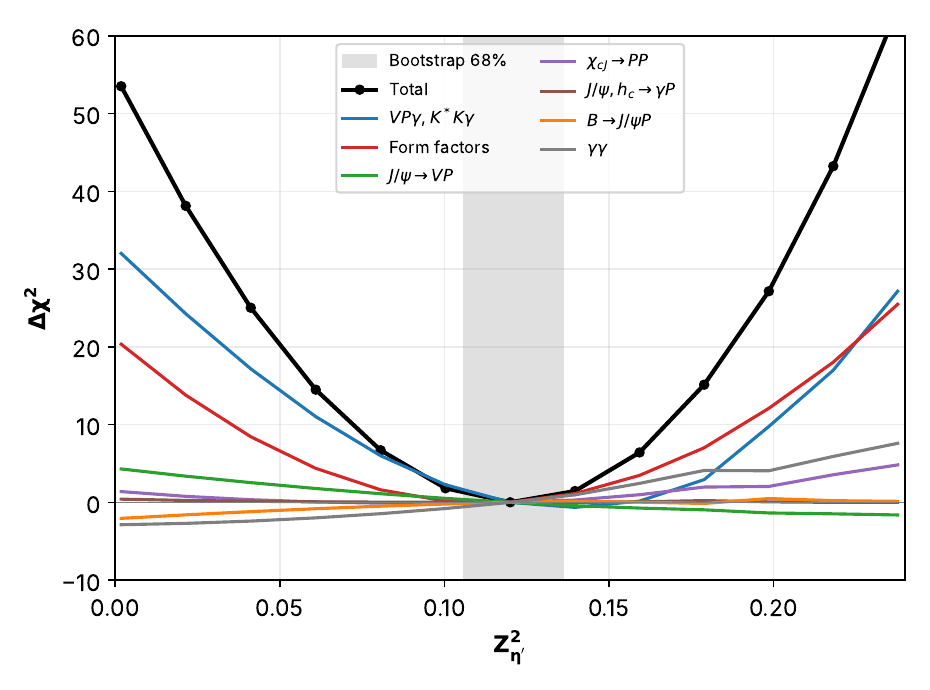}
 \caption{Profile of $\Delta\chi^2$ as a function of $Z_{\eta'}^2$
 (black) and contributions of the individual sectors, each relative to
 its value at the minimum. The shaded band is the central $68\%$
 interval of the bootstrap distribution.}
 \label{fig:z2-profile}
\end{figure}

The profile of $\chi^2$ as a function of $Z_{\eta'}^2$ is shown in
Fig.~\ref{fig:z2-profile}, together with the contributions of the
individual sectors. At each point all other parameters are
reoptimized. The minimum is at
\begin{equation}
 Z_{\eta'}^2=0.121\pm0.015 ,
 \label{eq:z2-result}
\end{equation}
where the uncertainty is the standard deviation of the bootstrap
distribution. The bootstrap gives the intervals $0.104$--$0.134$ (68\%) and
$0.088$--$0.149$ (95\%); the profile likelihood gives the same width. For the
$\eta$ we obtain $Z_\eta^2=0.016^{+0.009}_{-0.006}$.

The evidence comes mainly from the radiative transitions and, under
the assumptions discussed in Sec.~\ref{subsec:sector-tff}, from the
transition form factors. The $J/\psi\to VP$ and $\chi_{cJ}\to PP$ data
are consistent with the admixture but add little, whereas the
two-photon widths and the $B$ decays slightly prefer a smaller value.

\paragraph{Significance.}
We test two null hypotheses against the full model. In the first,
no additional state is present: $\phi_{24}=\phi_{34}=0$ and
$h_\omega=h_\phi=0$. Then $Z_\eta=Z_{\eta'}=0$, and the direct
couplings, which multiply $Z_P$, are not defined under the null
hypothesis. The conditions of Wilks' theorem \cite{Wilks:1938dza} are therefore not
satisfied, and the distribution of $\Delta\chi^2$ need not follow a
$\chi^2$ distribution with the naive number of degrees of freedom. In
the second null hypothesis, only the $\eta'$ admixture is set to zero,
$Z_{\eta'}^2=0$, while all other parameters, including $Z_\eta^2$, are
free. In the isospin limit this is the single constraint
$\tan\phi_{34}=-\tan\phi_{23}\sin\phi_{24}$, cf.\
Eq.~(\ref{eq:mix-etaetap}): the additional state then mixes only in a
direction orthogonal to the $\eta'$. Rejecting it shows that the data
require an $X_0$ component specifically in the $\eta'$.

The distribution of $\Delta\chi^2$ under the first null hypothesis was
determined from 300 parametric bootstrap samples, generated from the
best fit under this hypothesis and refitted with both the null and the
full model. It is consistent with a $\chi^2$ distribution with four
degrees of freedom (mean $3.95$, Kolmogorov--Smirnov probability
$0.95$); the largest value observed is $14.7$. We therefore convert
all values of $\Delta\chi^2(0)$ in Table~\ref{tab:systematics} into
two-sided Gaussian significances using $\chi^2(4)$.
Since 300 samples resolve tail probabilities only down to about
$1/300$ and all quoted $\Delta\chi^2$ values exceed $14.7$, the
significances rely on the $\chi^2(4)$ form in the tail. For the one-parameter test $Z_{\eta'}^2=0$ the
procedure is conservative: 300 samples generated under the second null
hypothesis give a distribution close to $\chi^2(1)$, with mean $1.07$
and largest value $12.3$, which would yield significances higher by
about $0.9\sigma$.

\subsection{Systematic variations}
\label{sec:systematics}

Table~\ref{tab:systematics} lists the results of variations of the
data selection and of the model. For each variation we give $\chi^2$,
$Z_{\eta'}^2$, the flavor direction $\alpha$, and the increase of
$\chi^2$ when $Z_{\eta'}^2$ is fixed to zero.

\begin{table*}[htbp]
\centering
\caption{Systematic variations of the global fit. ``ndf'' is the number
of degrees of freedom; $\Delta\chi^2(0)$ is the increase of $\chi^2$
for $Z_{\eta'}^2=0$. In the two singlet variants, the direct couplings
in $J/\psi\to VP$ follow the flavor-singlet pattern
(Sec.~\ref{subsec:disc-alpha}); in the second, the same relative
coupling $z$ of $X_0$ to gluons is used in all gluon-mediated
processes.}
\label{tab:systematics}
\renewcommand{\arraystretch}{1.12}
\begin{tabular}{lrrrrr}
\hline\hline
Variation & $\chi^2$ & ndf & $Z_{\eta'}^2$ & $\alpha$ ($^\circ$) & $\Delta\chi^2(0)$ \\
\hline
Main fit                                        & 80.4 & 58 & 0.121 & 30.4 & 53.5 \\
$J/\psi\to\phi\pi^0$, small solution            & 85.6 & 59 & 0.114 & 32.2 & 51.3 \\
$J/\psi\to\phi\pi^0$, large solution            & 94.5 & 59 & 0.106 & 33.2 & 42.5 \\
With $\eta'\to\rho^0\gamma$                     & 93.3 & 59 & 0.106 & 33.3 & 42.6 \\
Universal direct coupling $z$ free              & 79.1 & 57 & 0.120 & 30.1 & 52.1 \\
Singlet coupling, $h_\phi/h_\omega=(1-\epsilon_V)/\sqrt2$ & 113.6 & 59 & 0.114 & 23.4 & 50.9 \\
Common gluonic vertex, $w_P\to w_P+z\,Z_P$                & 123.5 & 59 & 0.119 & 35.1 & 52.9 \\
Separate gluonic terms for $B^0$ and $B_s$      & 73.2 & 57 & 0.121 & 28.7 & 54.9 \\
No gluonic term in $B$ decays ($r_B=0$)         & 84.6 & 59 & 0.131 & 31.0 & 68.0 \\
$a_2$ free (no lattice constraint)              & 79.5 & 56 & 0.116 & 29.3 & 29.1 \\
$P$-wave barrier ($R=3$\,GeV$^{-1}$) in $J/\psi\to VP$ and $B$ decays & 87.3 & 58 & 0.124 & 31.1 & 56.4 \\
Free scale parameters $\Lambda_n$, $\Lambda_s$  & 79.5 & 56 & 0.112 & 29.4 & 29.8 \\
Shape functions with four coefficients          & 78.1 & 54 & 0.130 & 29.8 & 24.7 \\
NLO factor, $a_2$ free                          & 80.0 & 56 & 0.108 & 29.3 & 25.3 \\
NLO factor, lattice constraint                  & 112.1 & 58 & 0.042 & 33.8 & 5.5 \\
Without $J/\psi\to VP$                          & 76.8 & 55 & 0.118 & 32.0 & 49.5 \\
Without form factors                            & 34.2 & 17 & 0.132 & 28.6 & 24.7 \\
Decays only (no $J/\psi\to VP$, no form factors)& 31.0 & 14 & 0.118 & 29.9 & 17.9 \\
\hline\hline
\end{tabular}
\end{table*}

All variations with an acceptable fit give $Z_{\eta'}^2$ between
$0.106$ and $0.132$ and $\alpha$ between $28.6^\circ$ and $33.3^\circ$.
The largest downward shifts come from including $\eta'\to\rho^0\gamma$
or the large $\phi\pi^0$ solution; both increase $\chi^2$ by more than
13 and require a sizable isospin violation, $\epsilon_{12}=0.026$ and
$0.030$, respectively. A universal direct coupling $z$ runs to the
boundary of its range and improves $\chi^2$ by only $1.3$. The two
variants with singlet-type couplings of $X_0$ increase $\chi^2$ by 33
and 43 and are not acceptable fits; their $\alpha$ values are not
stable. They are discussed in Sec.~\ref{subsec:disc-alpha}; the
admixture and its significance are nevertheless unchanged.
Separate gluonic terms in $B^0$ and $B_s$ decays,
$r_B^{d}=0.062\pm0.035$ and $r_B^{s}=-0.046\pm0.016$, remove the
tension in the $B$ sector ($\Delta\chi^2=-7.2$, Sec.~\ref{subsec:sector-B})
but leave $Z_{\eta'}^2$ unchanged. The one
variation with a substantially smaller admixture combines the
next-to-leading-order factor of Sec.~\ref{subsec:sector-tff} with the
lattice constraint; it increases $\chi^2$ by 32 and is disfavored by
the data. Without this combination, the systematic range is
\begin{equation}
 0.106\le Z_{\eta'}^2\le0.132 ,
\end{equation}
which is comparable with the statistical uncertainty.

\subsection{Mixing matrix and flavor content}
\label{subsec:global-matrix}

The mixing angles are $\phi_{23}=(38.0\pm0.4)^\circ$,
$\phi_{24}=(18.6\pm1.9)^\circ$, $\phi_{34}=(11.4\pm1.6)^\circ$, and
$\epsilon_{12}=0.010\pm0.008$. In the quark-flavor basis
\begingroup\setlength{\arraycolsep}{4pt}
$(\pi_3,\eta_{\rm NS},\eta_{\rm S},X_0)$ the mixing matrix is
\begin{equation}
\resizebox{0.97\columnwidth}{!}{$R=\begin{pmatrix}
 0.9999 & 0.010(7) & -0.001(1) & 0.003(2)\\
 -0.008(6) & 0.747(9) & -0.653(5) & 0.125(36)\\
 -0.006(5) & 0.583(8) & 0.734(8) & 0.348(22)\\
 0 & -0.319(32) & -0.187(27) & 0.929(10)
\end{pmatrix}$},
\label{eq:R-result}
\end{equation}
with the rows $\pi^0$, $\eta$, $\eta'$, $X$. In the octet--singlet
basis with the states $\pi_3$, $\eta_8$, $\eta_1$, $X_0$, the mixing
matrix $U=R\,T$ is
\begin{equation}
\resizebox{0.97\columnwidth}{!}{$U=\begin{pmatrix}
 0.9999 & 0.006(5) & 0.008(6) & 0.003(2)\\
 -0.008(6) & 0.965(3) & 0.233(10) & 0.125(36)\\
 -0.006(5) & -0.262(8) & 0.900(8) & 0.348(22)\\
 0 & -0.031(35) & -0.369(24) & 0.929(10)
\end{pmatrix}$}.
\label{eq:U-result}
\end{equation}
\endgroup
The uncertainties in parentheses refer to the last digits and are
obtained by linear error propagation. The probabilities are
\begin{align}
 \eta:&\quad |U_{\eta8}|^2=0.930,\ |U_{\eta1}|^2=0.054,\ Z_\eta^2=0.016,\nonumber\\
 \eta':&\quad |U_{\eta'8}|^2=0.069,\ |U_{\eta'1}|^2=0.810,\ Z_{\eta'}^2=0.121,\nonumber\\
 X:&\quad |U_{X1}|^2=0.136,\ |U_{XX_0}|^2=0.863 .
\end{align}
The pion is almost completely
given by $(u\bar u-d\bar d)/\sqrt2$. The state $X$ is dominated by
$X_0$; its quark-antiquark component is almost entirely flavor singlet
(Sec.~\ref{subsec:disc-alpha}).

\begin{figure}[t]
 \centering
 \includegraphics[width=0.95\linewidth]{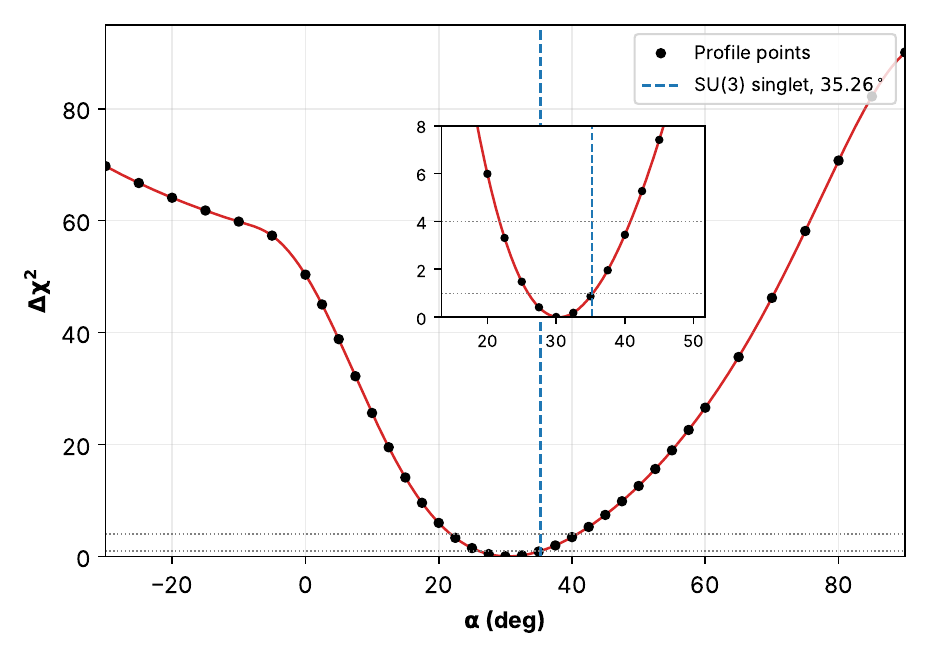}
 \caption{Profile of $\Delta\chi^2$ as a function of the flavor
 direction $\alpha$ of the additional mixing. At each point all other
 parameters are reoptimized. The dashed line marks the SU(3)-singlet
 direction; the dotted lines mark $\Delta\chi^2=1$ and $4$. The inset
 shows the region of the minimum.}
 \label{fig:alpha-profile}
\end{figure}

\paragraph{Flavor direction.}
The quark-antiquark component of the fourth state $X$ is characterized
by the angle $\alpha$ of Eq.~(\ref{eq:mix-alpha}). Its profile,
obtained by fixing $\alpha$ and reoptimizing all other parameters, is
shown in Fig.~\ref{fig:alpha-profile}. It has a single minimum,
\begin{equation}
 \alpha=\left(30.4^{+4.9}_{-4.5}\right)^\circ ,
 \label{eq:alpha-result}
\end{equation}
with a $2\sigma$ interval of $21.8^\circ$--$40.8^\circ$. The
SU(3)-singlet direction, $35.26^\circ$, lies at $\Delta\chi^2=0.97$.
The squared overlap of the flavor direction with the singlet is
$\cos^2(\alpha-35.26^\circ)=0.993$, and at least $0.97$ within one
standard deviation. Nonstrange and strange directions are excluded:
$\Delta\chi^2=50$ at $\alpha=0^\circ$ and $90$ at $\alpha=90^\circ$.
The quark-antiquark component mixed with $X_0$ is thus compatible with
the flavor singlet, as expected if $X_0$ mixes through gluons.
Along the profile, $Z_{\eta'}^2$ varies only between $0.11$ and $0.12$
for $20^\circ<\alpha<50^\circ$.

Whether the direct production of $X_0$ in $J/\psi\to VP$ follows the
same singlet pattern is discussed in Sec.~\ref{subsec:disc-alpha}.

\section{Discussion}
\label{sec:discussion}

\subsection{What the data establish}
\label{subsec:disc-robust}

The global fit requires an admixture of a state outside the
pseudoscalar quark-antiquark nonet in the $\eta'$, with
$Z_{\eta'}^2=0.121\pm0.015$ and a systematic range of $0.106$--$0.132$.
The admixture in the $\eta$ is small, $Z_\eta^2\simeq0.016$. The
strength of the evidence depends on which data and assumptions are
included, and we distinguish three levels.

The decay data alone, without $J/\psi\to VP$ and without the form
factors, give $3.2\sigma$. This evidence rests mainly on the radiative
transitions, where the flavor components enter through the
well-tested quark model; the two-photon widths alone slightly
disfavor the admixture. Its main model dependence lies in
the wave-function overlaps $Z_q$ and $Z_s$, which are fitted, and in
the treatment of $\eta'\to\rho^0\gamma$ (Sec.~\ref{subsec:sector-radiative}).
Including this channel lowers $Z_{\eta'}^2$ to $0.106$ but does not
remove the admixture.

The transition form factors raise the significance to
$4.0$--$4.6\sigma$ without the lattice constraint on $a_2$, depending
on the form-factor parametrization, and to $6.5\sigma$ with it. The
latter value relies on the leading-order relation between the
plateau of $Q^2F_{P\gamma}$ and the quark content
(Sec.~\ref{subsec:sector-tff}). As long as the next-to-leading-order
corrections, including the two-gluon distribution amplitude, are not
under control at $Q^2\lesssim5$\,GeV$^2$, we regard it as conditional.

The hadronic decays $J/\psi\to VP$ and $\chi_{cJ}\to PP$ are
consistent with the admixture but do not determine it. They do,
however, provide a nontrivial consistency check: once the $\eta'$
contains an admixture, the large rate of $J/\psi\to\phi\eta'$ requires
a direct production of $X_0$ in $J/\psi$ decays. Its flavor pattern,
however, does not follow that expected for a pure flavor singlet
(Sec.~\ref{subsec:disc-alpha}).

The result agrees with the KLOE analysis of radiative decays and
two-photon widths, $Z_{\eta'}^2=0.115\pm0.036$~\cite{Ambrosino:2009sc},
and our fit restricted to the KLOE data selection reproduces this
value (Sec.~\ref{subsec:sector-radiative}). The global fit reduces the
uncertainty by more than a factor of two, and the additional sectors do not
shift the central value.

\subsection{Flavor structure of the additional state}
\label{subsec:disc-alpha}

The quark-antiquark component that mixes with $X_0$ has the flavor
direction $\alpha=(30.4^{+4.9}_{-4.5})^\circ$. The fit has a single
minimum in $\alpha$; nonstrange ($\alpha=0^\circ$) and strange
($\alpha=90^\circ$) directions are excluded by $\Delta\chi^2=50$ and
$90$, respectively. The SU(3)-singlet direction, $35.26^\circ$, lies
within one standard deviation, and the squared overlap with the
singlet is $0.993$; directions between about $22^\circ$ and $41^\circ$
are allowed at $2\sigma$. The additional state thus mixes with a
quark-antiquark component compatible with the combination
$\sqrt2\,\eta_{\rm NS}+\eta_{\rm S}$ that is created from gluons. For a
flavor-singlet $X_0$, exact SU(3) allows mixing only with $\eta_1$;
the mixing pattern is therefore consistent with a gluonic nature of
$X_0$.

A flavor-singlet $X_0$ also implies a definite flavor pattern of its
direct production. In $J/\psi\to VP$ the direct terms $h_V g\,Z_P$ in
Eq.~(\ref{eq:vp-eta}) then differ only by the vector side, in the same
way as the singlet term $r_V\,w_P$:
$h_\phi/h_\omega=(1-\epsilon_V)/\sqrt2=0.50\pm0.03$, with equal signs.
The fit gives $h_\omega=0.37\pm1.21$ and $h_\phi=-0.40\pm0.57$. The
large errors reflect a correlation of $\rho=0.99$ between the two
couplings and $|\rho|\ge0.99$ with $r_V$; perpendicular to this
correlation the couplings are determined to $\pm0.07$. Imposing the
singlet relation and refitting all parameters increases $\chi^2$ by
33, entirely in the $J/\psi\to VP$ sector. The data require a ratio 
$h_\phi/h_\omega$ different from the singlet
value; in the main fit the two couplings even have opposite signs, so
that the direct term reduces $J/\psi\to\omega\eta'$ and enhances
$J/\psi\to\phi\eta'$. With a $P$-wave barrier factor instead of $p^3$
(Table~\ref{tab:systematics}) the signs agree, but the singlet relation
still increases $\chi^2$ by 27. Requiring a common gluonic vertex in all
gluon-mediated processes, $w_P\to w_P+z\,Z_P$, increases $\chi^2$ by
43. Neither constraint affects the admixture: $Z_{\eta'}^2$ stays
between $0.11$ and $0.13$, and the significance of $Z_{\eta'}^2\neq0$
is unchanged. The direct production of $X_0$ in $J/\psi\to VP$ therefore does not
follow the pattern expected for a pure flavor singlet. This may
indicate that $X_0$ is not a pure singlet. An octet component of $X_0$
would, however, mix with $\eta_8$ and hence predominantly with the
$\eta$; the fit instead finds a small admixture in the $\eta$,
$Z_\eta^2=0.016$, and an almost pure singlet $q\bar q$ component of
$X$, with an octet fraction of about $0.1\%$. Alternatively, the
description of $J/\psi\to\omega\eta'$ and $\phi\eta'$, in particular
of SU(3) breaking on the vector side, could be too simple. The two
rates alone cannot distinguish between these possibilities, but the
mixing pattern favors the second.

In the octet--singlet basis, the $\eta'$ consists of $81\%$ singlet,
$7\%$ octet, and $12\%$ of the additional component; the $\eta$ is
$93\%$ octet. The fourth state $X$ is dominated by $X_0$ ($86\%$) with
a singlet admixture of $14\%$ and almost no octet component.

\subsection{Radial excitations of the pseudoscalar mesons}
\label{sec:radial-excitations}
Can $X_0$ be identified with one of the known radial excitations of
the pseudoscalar mesons? The mixing scheme requires only an additional
pseudoscalar state orthogonal to the ground-state nonet; this state
could be a radially excited quark-antiquark meson rather than a
gluonic one. The decay data do not determine the mass of $X$, so an
identification has to rest on the flavor structure: the state would
have to be an isoscalar whose $q\bar q$ content points close to the
SU(3)-singlet direction, $\alpha\simeq30^\circ$. We therefore examine
the isoscalar pseudoscalar mesons above 1\,GeV.

The spectroscopy of isoscalar pseudoscalar mesons between 1.2 and
1.5\,GeV has remained controversial. Three states, $\eta(1295)$,
$\eta(1405)$, and $\eta(1475)$, have frequently been considered. Such
an interpretation is difficult to accommodate within a conventional
quark model, which predicts only two isoscalar members of the first
radially excited pseudoscalar nonet.

We favor an interpretation in which the $\eta(1295)$ is not a genuine
resonance~\cite{Klempt:2007cp} and the structures conventionally called $\eta(1405)$ and
$\eta(1475)$ originate from a single resonance, denoted here by
$\eta(1440)$. Different peak positions in
different decay channels need not imply different resonance poles. An
early explanation invoked the momentum dependence and the node of a
radially excited wave function~\cite{Klempt:2004xg}. More recent
analyses have demonstrated that coupled-channel effects, interference,
and triangle singularities can produce substantial distortions of the
observed line shapes~\cite{Cheng:2024sus}. Thus, the complicated
experimental structures near 1.4--1.5\,GeV do not require two
independent resonances. Our preferred interpretation is therefore that
the region contains one prominent pseudoscalar resonance,
$\eta(1440)$, while we consider the $\eta(1295)$ not established. 

As pointed out by Lipkin~\cite{Lipkin:1981ak}, an SU(3)
flavor-singlet pseudoscalar cannot decay into $K^*\bar K+\mathrm{c.c.}$
in the SU(3) symmetry limit. The observed $K^*\bar K+\mathrm{c.c.}$
decay mode of the $\eta(1440)$ therefore requires a substantial octet
component, unless SU(3)-breaking effects are dominant. Hence we
identify the $\eta(1440)$ with the octet-like radial excitation
$\eta(2S)$. If the $\eta(1295)$ exists, it would be a nonstrange
radial excitation, corresponding to $\alpha\simeq0^\circ$, which is
excluded by the fit. Mixing with the radial excitations below
1.5\,GeV thus does not offer a satisfactory explanation for the
singlet-oriented contribution $X_0$.

Above 1.5\,GeV, three further isoscalar pseudoscalar mesons are known:
$\eta(1760)$, $X(1835)$, and
$\eta(2370)$~\cite{ParticleDataGroup:2026mpi}. Based on their masses,
we tentatively interpret the $\eta(1760)$ as the singlet-like radial
excitation $\eta'(2S)$ and the $X(1835)$ as $\eta(3S)$. The
$\eta(2370)$ has been discussed as a candidate for the pseudoscalar
glueball~\cite{BESIII:2023wfi,BESIII:2026mvn}.

In the four-state scheme, $X$ represents all components outside the
ground-state nonet. A gluonic $X_0$ would mix not only with $\eta$ and
$\eta'$ but also with their radial excitations, so that $X$ need not
correspond to a single resonance. If $X_0$ is gluonic, its strength is
expected mainly in a state such as the $\eta(2370)$, with smaller
fractions in the singlet-like $\eta(1760)$.

\subsection{A gluonic origin of $X_0$}
\label{sec:gluonic-origin}
The global fit favors an additional contribution $X_0$ that mixes with
a quark-antiquark component compatible with a flavor singlet. We interpret this
contribution as evidence for gluonic dynamics in the pseudoscalar
singlet sector.

The divergence of the flavor-singlet axial current contains the
gluonic topological charge density,
\begin{equation}
\partial_\mu J_5^\mu =
2i\sum_q m_q\bar q\gamma_5q
+\frac{N_f\alpha_s}{4\pi}
G_{\mu\nu}^a\widetilde G^{a\mu\nu},
\end{equation}
with $J_5^\mu=\sum_q\bar q\gamma^\mu\gamma_5q$, the gluon field strength
$G^a_{\mu\nu}$, its dual
$\widetilde G^{a\mu\nu}=\frac12\epsilon^{\mu\nu\rho\sigma}G^a_{\rho\sigma}$,
and $N_f=3$ light flavors. The anomalous term distinguishes the flavor-singlet pseudoscalar
channel from the octet channels, and its role in generating the large
mass of the $\eta'$ is described by the Witten--Veneziano
mechanism~\cite{Veneziano:1979ec,Witten:1979vv}. The same operator
creates pseudoscalar glueballs from the vacuum. The axial anomaly and
mixing with a pseudoscalar glueball are therefore not independent
explanations: if the anomaly generates the $\eta'$ mass, the same
interaction generically couples the quark-antiquark states to the
glueball~\cite{Kawarabayashi:1980dp,Rosenzweig:1981cu}.
Later analyses used the anomalous Ward identities or chiral
Lagrangians to estimate the mass of the pseudoscalar glueball from
$\eta$--$\eta'$--$G$ mixing; the results range from
$1.4$\,GeV~\cite{Cheng:2008ss} to above
$2$\,GeV~\cite{Mathieu:2009sg,Tsai:2011dp,Qin:2017qes} and depend
sensitively on the input mixing angles.

The gluonic component of the $\eta'$ and the large $\eta'$ mass can
thus be understood as two consequences of the axial anomaly. In this
picture, $Z_{\eta'}^2$ measures the admixture of a gluonic state within
the adopted mixing scheme. It should not be identified with a
scheme-independent probability of a glueball in the $\eta'$ wave
function.
\subsection{Open issues}
\label{subsec:disc-open}

Several improvements of the input would sharpen the result. A
next-to-leading-order analysis of the transition form factors with
the two-gluon distribution amplitude would remove the main
model dependence of the form-factor sector. Measurements of the
$\eta'$ form factor at $Q^2>5$\,GeV$^2$ would test the plateau
directly. The PDG Live average for $J/\psi\to\phi\eta'$ combines
inconsistent measurements, and the two solutions for
$J/\psi\to\phi\pi^0$ are mutually exclusive; both affect the
determination of the direct couplings and of isospin violation. A
separation of the resonant and nonresonant parts of
$\eta'\to\pi^+\pi^-\gamma$ would allow the inclusion of
$\eta'\to\rho^0\gamma$. Finally, more precise data on
$B^0\to J/\psi\eta^{(\prime)}$ would test the spectator picture, in
which the present data prefer a larger nonstrange component of the
$\eta$ than the mixing allows (Sec.~\ref{subsec:sector-B}).

\section{Summary}
\label{sec:summary}

We have analyzed $\eta$--$\eta'$ mixing in a global fit to radiative
transitions of light mesons, two-photon widths, spacelike transition
form factors, $B$-meson decays to $J/\psi P$, radiative $J/\psi$ and
$h_c$ decays, hadronic $J/\psi\to VP$ decays, and $\chi_{cJ}\to PP$,
using PDG Live as
uniform data source. The pseudoscalars $\pi^0,\eta,\eta'$ are described
as mixtures of the quark-flavor states and an additional state $X_0$
in an SO(4) scheme with a single isospin-violating parameter. All
production amplitudes are built from three blocks: connected quark
lines, the disconnected flavor-singlet combination, and direct
couplings of $X_0$.

The fit describes 85 measurements with $\chi^2=80.4$ for 58 degrees
of freedom. The admixture of $X_0$ in the $\eta'$ is
\begin{equation}
 Z_{\eta'}^2=0.121\pm0.015\ ({\rm stat})\,,\qquad
 0.106\le Z_{\eta'}^2\le0.132\ ({\rm syst}),
\end{equation}
and that in the $\eta$ is $Z_\eta^2\simeq0.016$. The significance is
$3.2\sigma$ from the decays alone and $4.0$--$6.5\sigma$ with the
transition form factors, depending on the treatment of the
distribution amplitudes. The quark-antiquark component mixed with
$X_0$ has the flavor direction $\alpha=(30.4^{+4.9}_{-4.5})^\circ$,
compatible with the SU(3) singlet. $X_0$ is also produced directly in
$J/\psi\to VP$, but with a flavor pattern that does not follow that of
a pure singlet. We tentatively interpret the additional component as
gluonic, most naturally associated with the axial anomaly.

Isospin violation in the mixing is compatible with zero,
$\epsilon_{12}=0.010\pm0.008$; the large values found in earlier fits
of radiative decays originate from the channel $\eta'\to\rho^0\gamma$,
whose rate includes nonresonant $\pi^+\pi^-\gamma$. The spectator
picture of $B\to J/\psi P$ is confirmed by the ratio
$\mathcal B(B^0\to J/\psi\pi^0)/\mathcal B(B_s\to J/\psi\bar K^0)$,
and the SU(3) breaking of the gluon vertex in $J/\psi\to\gamma P$,
$q=0.75$, is close to $f_n/f_s$.

\subsection*{Acknowledgements}
C.A.M. acknowledges the hospitality of the HISKP and Bonn University 
where this work was carried out. He is also grateful for local support 
from the DFG  (Deutsche Forschungsgemeinschaft) through the Cluster of 
Excellence “Color meets Flavor”, EXC 3107 - Project-ID 533766364.
He also acknowledges his long term support from  the United States Department 
of Energy, Office of Science under contract DOE Grant No. DE-FG02-87ER40315.

\appendix
\section{Input data}
\label{app:data}

The measurements of the decay sectors are listed with the fit results
in Tables~\ref{tab:rad-data}, \ref{tab:B-data}, \ref{tab:gammaP-data},
\ref{tab:vp-data}, and \ref{tab:chic-data}, the two-photon widths in
Sec.~\ref{subsec:sector-tff}. All decay data are taken from PDG
Live~\cite{ParticleDataGroup:2026mpi}. Partial widths are products of
branching fractions and total widths; the uncertainties are combined
in quadrature. Upper limits at $90\%$ confidence level enter as
one-sided terms. Table~\ref{tab:constraints} lists the external
constraints, and Table~\ref{tab:tff-data} the spacelike transition
form factors.
\vfill
\begin{table}[htbp]
\centering
\caption{External constraints included in the $\chi^2$.}
\label{tab:constraints}
\renewcommand{\arraystretch}{1.12}
\begin{tabular}{llr}
\hline\hline
Quantity & Value & Source \\
\hline
$f_n/f_\pi$ & $1.00\pm0.01$ & \cite{Ambrosino:2009sc} \\
$f_s/f_\pi$ & $1.352\pm0.007$ & \cite{Ambrosino:2009sc} \\
$a_2^{n}$, $a_2^{s}$ at 1\,GeV & $0.14\pm0.04$ & \cite{RQCD:2019osh} \\
BaBar normalization & $1.000\pm0.029$ & \cite{BaBar:2011nrp} \\
$k_V$ (VMD, $J/\psi\to\gamma\pi^0$) & $1.00\pm0.15$ & assumed \\
$N_d=\mathcal B(\bar B_s\to J/\psi\bar K^0)$ & $(3.84\pm0.48)\times10^{-5}$ & $^{a}$ \\
$N_s=\mathcal B(B^0\to J/\psi K^0)$ & $(8.91\pm0.92)\times10^{-4}$ & $^{a}$ \\
\hline\hline
\multicolumn{3}{l}{\footnotesize $^{a}$PDG Live with an additional $10\%$
uncertainty (Sec.~\ref{subsec:sector-B}).}
\end{tabular}
\end{table}

\begin{table}[htbp]
\centering
\caption{Spacelike transition form factors $Q^2F_{P\gamma}(Q^2)$ used in
the fit, with $Q^2$ in GeV$^2$ and $Q^2F$ in MeV. The BaBar values are
given before the normalization correction. The $\eta'$ data are from
BESIII~\cite{BESIII:2026bks}; the $\eta$ data are from
CELLO~\cite{CELLO:1990klc}, CLEO~\cite{CLEO:1997fho}, and
BaBar~\cite{BaBar:2011nrp}.}
\label{tab:tff-data}
\renewcommand{\arraystretch}{1.05}
\begin{tabular}{lrr@{\qquad}rr}
\hline\hline
\multicolumn{3}{c}{$\eta$} & \multicolumn{2}{c}{$\eta'$ (BESIII)} \\
Experiment & $Q^2$ & $Q^2F$ & $Q^2$ & $Q^2F$ \\
\hline
CELLO & 0.62 & $95.7\pm13.0$ & 0.170 & $53.0\pm1.5$ \\
CELLO & 1.02 & $106.4\pm20.1$ & 0.299 & $74.2\pm1.7$ \\
CELLO & 1.43 & $113.7\pm26.4$ & 0.375 & $88.3\pm1.8$ \\
CELLO & 2.23 & $164.5\pm28.9$ & 0.424 & $94.4\pm1.8$ \\
CLEO & 1.73 & $141.7\pm12.3$ & 0.476 & $103.0\pm2.3$ \\
CLEO & 2.23 & $156.0\pm13.6$ & 0.525 & $108.4\pm2.9$ \\
CLEO & 2.74 & $180.7\pm16.1$ & 0.599 & $121.2\pm2.5$ \\
CLEO & 3.24 & $176.8\pm21.2$ & 0.721 & $131.1\pm2.5$ \\
CLEO & 3.74 & $166.4\pm31.4$ & 0.896 & $146.7\pm3.2$ \\
CLEO & 4.46 & $188.5\pm26.5$ & 1.096 & $160.9\pm3.6$ \\
CLEO & 5.68 & $204.1\pm29.1$ & 1.344 & $177.6\pm4.6$ \\
CLEO & 7.58 & $198.9\pm41.9$ & 1.646 & $191.4\pm5.9$ \\
BaBar & 4.47 & $143.4\pm4.4$ & 1.988 & $199.5\pm6.7$ \\
BaBar & 5.47 & $142.7\pm4.9$ & 2.389 & $212.1\pm8.7$ \\
BaBar & 6.89 & $142.6\pm5.2$ & 2.788 & $222.7\pm12.4$ \\
BaBar & 8.92 & $151.2\pm6.7$ & 3.234 & $233.9\pm14.3$ \\
BaBar & 10.96 & $158.5\pm8.5$ & 3.961 & $252.1\pm15.4$ \\
BaBar & 12.92 & $146.5\pm12.1$ & 5.174 & $230.9\pm23.2$ \\
BaBar & 15.38 & $178.9\pm12.1$ &  &  \\
BaBar & 18.34 & $151.6\pm17.8$ &  &  \\
BaBar & 22.33 & $166.0\pm20.2$ &  &  \\
BaBar & 27.23 & $166.7\pm36.6$ &  &  \\
BaBar & 34.38 & $205.9\pm39.0$ &  &  \\
\hline\hline
\end{tabular}
\end{table}
\bibliographystyle{unsrt}

\begin{thebibliography}{99}

\bibitem{Witten:1978bc}
Edward Witten.
\newblock {Instantons, the Quark Model, and the 1/n Expansion}.
\newblock {\em Nucl. Phys. B}, 149:285--320, 1979.

\bibitem{tHooft:1976rip}
Gerard 't~Hooft.
\newblock {Symmetry Breaking Through Bell-Jackiw Anomalies}.
\newblock {\em Phys. Rev. Lett.}, 37:8--11, 1976.

\bibitem{Veneziano:1979ec}
G.~Veneziano.
\newblock {U(1) Without Instantons}.
\newblock {\em Nucl. Phys. B}, 159:213--224, 1979.

\bibitem{Feldmann:1998vh}
T.~Feldmann, P.~Kroll, and B.~Stech.
\newblock {Mixing and decay constants of pseudoscalar mesons}.
\newblock {\em Phys. Rev. D}, 58:114006, 1998.

\bibitem{Feldmann:1998sh}
T.~Feldmann, P.~Kroll, and B.~Stech.
\newblock Mixing and decay constants of pseudoscalar mesons: The sequel.
\newblock {\em Phys. Lett. B}, 449:339--346, 1999.

\bibitem{Sarantsev:2021ein}
A.~V. Sarantsev, I.~Denisenko, U.~Thoma, and E.~Klempt.
\newblock {Scalar isoscalar mesons and the scalar glueball from radiative $J/\psi$ decays}.
\newblock {\em Phys. Lett. B}, 816:136227, 2021.

\bibitem{Klempt:2021wpg}
Eberhard Klempt and Andrey~V. Sarantsev.
\newblock {Singlet-octet-glueball mixing of scalar mesons}.
\newblock {\em Phys. Lett. B}, 826:136906, 2022.

\bibitem{BESIII:2023wfi}
Medina Ablikim et~al.
\newblock {Determination of Spin-Parity Quantum Numbers of X(2370) as $0^{-+}$ from $J/\psi\to\gamma K_S ^0K_S ^0\eta'$}.
\newblock {\em Phys. Rev. Lett.}, 132(18):181901, 2024.

\bibitem{BESIII:2026mvn}
Medina Ablikim et~al.
\newblock {Lightest $0^{-+}$ Glueball as Dominant Constituent of $X(2370)$}, 7 2026.
\newblock arXiv:2607.20366.

\bibitem{BESIII:2022chl}
M.~Ablikim et~al.
\newblock {Study of {\ensuremath{\eta}}(1405)/{\ensuremath{\eta}}(1475) in $ J/\psi \to \gamma {K}_S^0{K}_S^0{\pi}^0 $ decay}.
\newblock {\em JHEP}, 03:121, 2023.

\bibitem{Bramon:1997mf}
A.~Bramon, R.~Escribano, and M.~D. Scadron.
\newblock {Mixing of $\eta - \eta^\prime$ mesons in $J/\psi$ decays into a vector and a pseudoscalar meson}.
\newblock {\em Phys. Lett. B}, 403:339--343, 1997.

\bibitem{Escribano:2007cd}
Rafel Escribano and Jordi Nadal.
\newblock {On the gluon content of the $\eta$ and $\eta^\prime$ mesons}.
\newblock {\em JHEP}, 05:006, 2007.

\bibitem{Escribano:2008rr}
R.~Escribano.
\newblock {$\eta^\prime$ gluonic content and $J/\psi \to VP$ decays}.
\newblock {\em Nucl. Phys. B Proc. Suppl.}, 181-182:226--230, 2008.

\bibitem{Ambrosino:2009sc}
F.~Ambrosino et~al.
\newblock {A Global fit to determine the pseudoscalar mixing angle and the gluonium content of the $\eta^\prime$ meson}.
\newblock {\em JHEP}, 07:105, 2009.

\bibitem{BESIII:2023fai}
M.~Ablikim et~al.
\newblock {Improved measurement of the branching fractions for $J/\psi\to\gamma\pi^0$, $\gamma\eta$ and $\gamma\eta^\prime$}.
\newblock {\em Phys. Rev. D}, 108(9):092002, 2023.

\bibitem{Belle:2012aa}
J.~Li et~al.
\newblock {First observation of $B_s^0\to J/\psi\eta$ and $B_s^0\to J/\psi\eta'$}.
\newblock {\em Phys. Rev. Lett.}, 108:181808, 2012.

\bibitem{LHCb:2025sgp}
Roel Aaij et~al.
\newblock {Improved measurement of {\ensuremath{\eta}}/{\ensuremath{\eta}}' mixing in $ {B}_{(s)}^0\to J/\psi {\eta}^{\left(\prime \right)} $ decays}.
\newblock {\em JHEP}, 10:113, 2025.

\bibitem{Seiden:1988rr}
Abraham Seiden, Hartmut F.~W. Sadrozinski, and Howard~E. Haber.
\newblock {Doubly {OZI} Violating Effects in $J/\psi$ Decays}.
\newblock {\em Phys. Rev. D}, 38:824, 1988.

\bibitem{Escribano:2026qnj}
Rafel Escribano and Emilio Royo.
\newblock {Is there gluonium in the $\eta^\prime$? The flavour structure of $\eta$ and $\eta^\prime$ mixing in radiative $V\to P\gamma$ and $P\to V\gamma$ decays}, 10 2026.
\newblock arXiv:2610.25216.

\bibitem{ParticleDataGroup:2026mpi}
F.~Takahashi et~al.
\newblock {Review of Particle Physics}.
\newblock {\em Int. J. Mod. Phys. A}, 41(22):2630011, 2026.

\bibitem{Zhao:2005im}
Qiang Zhao.
\newblock {A Coherent study of $\chi_{c0,2} \to VV, PP$ and $SS$}.
\newblock {\em Phys. Rev. D}, 72:074001, 2005.

\bibitem{Zhao:2007ze}
Qiang Zhao.
\newblock {$\chi_{c0,2}$ decay into light meson pairs and its implication of the scalar meson structures}.
\newblock {\em Phys. Lett. B}, 659:221--227, 2008.

\bibitem{Bramon:2000fr}
A.~Bramon, R.~Escribano, and M.~D. Scadron.
\newblock {Radiative $V P \gamma$ transitions and $\eta - \eta^\prime$ mixing}.
\newblock {\em Phys. Lett. B}, 503:271--276, 2001.

\bibitem{FlavourLatticeAveragingGroupFLAG:2024oxs}
Y.~Aoki et~al.
\newblock {FLAG review 2024}.
\newblock {\em Phys. Rev. D}, 113(1):014508, 2026.

\bibitem{CELLO:1990klc}
H.~J. Behrend et~al.
\newblock {A Measurement of the $\pi^0$, $\eta$ and $eta^\prime$ electromagnetic form-factors}.
\newblock {\em Z. Phys. C}, 49:401--410, 1991.

\bibitem{CLEO:1997fho}
J.~Gronberg et~al.
\newblock {Measurements of the meson - photon transition form-factors of light pseudoscalar mesons at large momentum transfer}.
\newblock {\em Phys. Rev. D}, 57:33--54, 1998.

\bibitem{BaBar:2011nrp}
P.~del Amo~Sanchez et~al.
\newblock {Measurement of the $\gamma \gamma^* \to \eta$ and $\gamma \gamma^* \to \eta'$ transition form factors}.
\newblock {\em Phys. Rev. D}, 84:052001, 2011.

\bibitem{BESIII:2026bks}
M.~Ablikim et~al.
\newblock {High-precision measurement of the space-like $\eta^\prime$ transition form factor}, 8 2026.
\newblock arXiv:2608.12793.

\bibitem{Lepage:1980fj}
G.~Peter Lepage and Stanley~J. Brodsky.
\newblock {Exclusive Processes in Perturbative Quantum Chromodynamics}.
\newblock {\em Phys. Rev. D}, 22:2157--2198, 1980.

\bibitem{Brodsky:1981rp}
Stanley~J. Brodsky and G.~Peter Lepage.
\newblock {Large Angle Two Photon Exclusive Channels in Quantum Chromodynamics}.
\newblock {\em Phys. Rev. D}, 24:1808, 1981.

\bibitem{Feldmann:1998yc}
Thorsten Feldmann and Peter Kroll.
\newblock {Interpolation formulas for the $\eta \gamma$ and $\eta^\prime \gamma$ transition form factors}.
\newblock {\em Phys. Rev. D}, 58:057501, 1998.

\bibitem{Kroll:2012gsh}
Peter Kroll and Kornelija Passek-Kumericki.
\newblock {The {\ensuremath{\eta}} ({\ensuremath{\eta}}') $\gamma$ transition form factor and the gluon{\textendash}gluon distribution amplitude}.
\newblock {\em J. Phys. G}, 40:075005, 2013.

\bibitem{RQCD:2019osh}
G.~S. Bali et~al.
\newblock {Light-cone distribution amplitudes of pseudoscalar mesons from lattice QCD}.
\newblock {\em JHEP}, 08:065, 2019.
\newblock [Addendum: JHEP 11, 037 (2020)].

\bibitem{Agaev:2014wna}
S.~S. Agaev, V.~M. Braun, N.~Offen, F.~A. Porkert, and A.~Sch{\"a}fer.
\newblock {Transition form factors $\gamma^*\gamma\to\eta$ and $\gamma^*\gamma\to\eta'$ in QCD}.
\newblock {\em Phys. Rev. D}, 90(7):074019, 2014.

\bibitem{Wilks:1938dza}
S.~S. Wilks.
\newblock {The Large-Sample Distribution of the Likelihood Ratio for Testing Composite Hypotheses}.
\newblock {\em Annals Math. Statist.}, 9(1):60--62, 1938.

\bibitem{Klempt:2007cp}
Eberhard Klempt and Alexander Zaitsev.
\newblock {Glueballs, Hybrids, Multiquarks. Experimental facts versus QCD inspired concepts}.
\newblock {\em Phys. Rept.}, 454:1--202, 2007.

\bibitem{Klempt:2004xg}
E.~Klempt.
\newblock {The Glueball candidate $\eta(1440)$ as $\eta$ radial excitation}.
\newblock In {\em {32nd Int. Conf. on High Energy Physics}}, pages 1082--1085, 9 2004.

\bibitem{Cheng:2024sus}
Yin Cheng, Lin Qiu, and Qiang Zhao.
\newblock {Understanding the nontrivial isoscalar pseudoscalar structures in the $K_SK_S\pi^0$ spectra in the $J/\psi$ radiative decay}.
\newblock {\em Phys. Rev. D}, 111(11):114015, 2025.

\bibitem{Lipkin:1981ak}
Harry~J. Lipkin.
\newblock {Glueballs versus Quarkonium: Flavour Symmetry Signatures}.
\newblock {\em Phys. Lett. B}, 109:326--330, 1982.

\bibitem{Witten:1979vv}
Edward Witten.
\newblock {Current Algebra Theorems for the U(1) Goldstone Boson}.
\newblock {\em Nucl. Phys. B}, 156:269--283, 1979.

\bibitem{Kawarabayashi:1980dp}
Ken Kawarabayashi and Nobuyoshi Ohta.
\newblock {The Problem of $\eta$ in the Large $N$ Limit: Effective Lagrangian Approach}.
\newblock {\em Nucl. Phys. B}, 175:477--492, 1980.

\bibitem{Rosenzweig:1981cu}
C.~Rosenzweig, A.~Salomone, and J.~Schechter.
\newblock {A Pseudoscalar Glueball, the Axial Anomaly and the Mixing Problem for Pseudoscalar Mesons}.
\newblock {\em Phys. Rev. D}, 24:2545--2548, 1981.

\bibitem{Cheng:2008ss}
Hai-Yang Cheng, Hsiang-nan Li, and Keh-Fei Liu.
\newblock {Pseudoscalar glueball mass from $\eta - \eta^\prime - G$ mixing}.
\newblock {\em Phys. Rev. D}, 79:014024, 2009.

\bibitem{Mathieu:2009sg}
Vincent Mathieu and Vicente Vento.
\newblock {Pseudoscalar glueball and $\eta - \eta^\prime$ mixing}.
\newblock {\em Phys. Rev. D}, 81:034004, 2010.

\bibitem{Tsai:2011dp}
Yu-Dai Tsai, Hsiang-nan Li, and Qiang Zhao.
\newblock {$\eta_c$ mixing effects on charmonium and $B$ meson decays}.
\newblock {\em Phys. Rev. D}, 85:034002, 2012.

\bibitem{Qin:2017qes}
Wen Qin, Qiang Zhao, and Xian-Hui Zhong.
\newblock {Revisiting the pseudoscalar meson and glueball mixing and key issues in the search for a pseudoscalar glueball state}.
\newblock {\em Phys. Rev. D}, 97(9):096002, 2018.

\end{thebibliography}

\end{document}